\PassOptionsToPackage{hyphens}{url}
\documentclass[letterpaper,twocolumn,10pt]{article}
\usepackage{usenix2019_v3}

\usepackage{xspace}
\usepackage{pifont}
\usepackage{booktabs}
\usepackage{url}
\usepackage{graphicx}
\usepackage{array}
\usepackage{tcolorbox}
\tcbuselibrary{skins}

\usepackage{caption}
\usepackage{etoolbox}
\makeatletter
\patchcmd{\@maketitle}
  {\vbox to 2.5in}
  {\vbox}
  {}{\PackageWarning{main}{title-block height patch failed}}
\patchcmd{\@maketitle}
  {\end{center}\par}
  {\end{center}\par\vskip 1.5em}
  {}{\PackageWarning{main}{title-block spacing patch failed}}
\makeatother

\newcounter{goal}
\newtcolorbox{goalbox}{colback=black!4, colframe=black!55, boxrule=0.4pt, arc=1pt,
  before upper={\refstepcounter{goal}\textbf{Goal~\thegoal:}~}}
\newcommand{\circled}[1]{\ding{\numexpr171+#1\relax}}

\begin{document}

\date{}

\newcommand{\name}{Unison\xspace}
\title{\Large \bf \name: Unifying Weight Synchronization and Weight Offloading\\for LLM RL Post-Training via CXL Memory Pool}

\author{
{\rm Xi Wang$^{1}$\quad Yizhuo Liang$^{2}$\quad Taeyoon Kim$^{3}$\quad Vinicius Petrucci$^{4}$\quad Felippe Vieira Zacarias$^{4}$}\\
{\rm Myeongjae Jeon$^{5}$\quad Seo Jin Park$^{2}$\quad Dong Li$^{1}$}\\[0.4em]
{\normalsize $^{1}$University of California, Merced\quad $^{2}$University of Southern California}\\
{\normalsize $^{3}$Ulsan National Institute of Science and Technology\quad $^{4}$Micron Technology\quad $^{5}$POSTECH}\\[0.3em]
{\small\upshape\ttfamily $^{1}$\{swang166, dli35\}@ucmerced.edu\quad $^{2}$\{yizhuoli, seojinpa\}@usc.edu\quad $^{3}$tykim8191@unist.ac.kr}\\
{\small\upshape\ttfamily $^{4}$\{vtavarespetr, fvieirazacar\}@micron.com\quad $^{5}$mj.jeon@postech.ac.kr}
}

\maketitle

\begin{abstract}
Reinforcement learning (RL) post-training of large language models runs a trainer and rollout workers on dedicated GPUs, so the rollout workers must obtain the updated weights after every update. We observe that the \emph{weight transfer} in existing RL systems is highly inefficient: it moves bytes that the reader does not need,  moves weights that do not change, and moves offloaded bytes unnecessarily. We argue that weight synchronization should be treated as a \emph{weight sharing} problem, not a weight transfer problem. We present \name, a unified weight pool: one copy of the weights in a CXL memory pool serving as both the trainer's offload tier and weight sharing tier. The trainer updates the copy in place, and each rollout worker reads only its own shard of each tensor, or only the changed elements, without the need of building a communication group or a predetermined transfer plan. We implement \name and evaluate it on a multi-node GPU cluster with a real CXL memory pool. Compared to state-of-the-art weight transfer systems, \name shortens the weight synchronization time by up to 4.0$\times$ with 400\,Gbps RDMA and 5.2$\times$ with 200\,Gbps RDMA on full weight synchronization, and by up to 7.8$\times$ and 109$\times$ on sparse weight synchronization.
\end{abstract}

\section{Introduction}
\label{sec:intro}

Reinforcement learning (RL) post-training gives large language models (LLMs) capabilities such as mathematical reasoning, coding, agentic software engineering, and alignment with human preferences~\cite{grpo,deepseekr1,rollart,openrlhf}.
RL post-training runs two engines: a training engine with multiple trainer workers and an inference engine with multiple rollout workers.
In each RL step, the rollout workers generate responses to prompts with current model weights, and the trainer updates the weights from the rewards of those responses.
Updated weights must be sent from trainer workers to rollout workers for every RL step.
This \textbf{weight synchronization} is a central challenge in efficient RL post-training.
NVIDIA~\cite{ncclm2n} reports that weight synchronization takes 29.4\% of the RL step time for DeepSeek-V3 on 256 GPUs.
Meta~\cite{weightbridge} reports that, in a deployed production workload, GPUs stall on weight synchronization for up to 27\% of total execution time.

\begin{figure}[t]
  \centering
  \includegraphics[width=\linewidth]{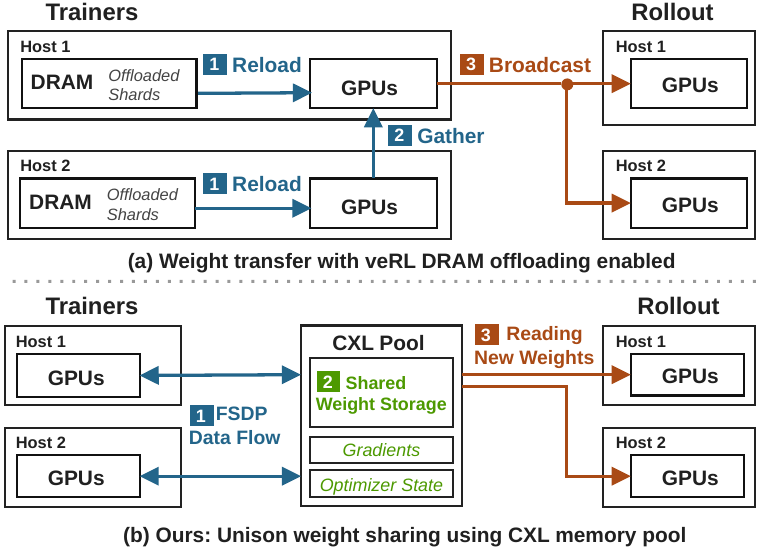}
  \caption{(a) weight transfer versus (b) weight sharing. }
  \label{fig:overview}
\end{figure}

RL post-training also faces a memory wall.
LLM training is starved for GPU memory capacity due to large model sizes, massive optimizer states, and large batch sizes.
Recent training frameworks~\cite{zerooffload,zeroinfinity,fsdp2docs}, therefore, offload the weights and optimizer states to CPU memory (i.e., local DRAM) instead of GPU memory and prefetch each layer to the GPU before a forward or backward pass needs that layer (\S\ref{sec:bg-offload}).
Under offloading, the trainer's weights reside in CPU memory rather than GPU memory, and GPU memory holds only the prefetched layers.

Existing systems treat weight synchronization as a \emph{weight transfer} problem.
These systems can be classified into  three types: 1) broadcast-based, 2) point-to-point-based (P2P-based), and 3) store-based.  The broadcast-based systems~\cite{hybridflow,openrlhf,slime} gather a complete copy of the tensor from the trainer workers and broadcast the tensor to all rollout workers with a collective communication library (e.g., NCCL, shown in Figure~\ref{fig:overview}(a)).
The P2P-based systems~\cite{fabriclib,milesp2p,weightbridge} selectively send the elements of the tensor to each rollout worker based on the worker's  needs. The communication in such systems is based upon a transfer plan built before the run, deciding which trainer worker sends which elements to which rollout worker.
The store-based systems %
let rollout workers fetch weights on demand, either from a CPU-resident store~\cite{rollart} or directly from a trainer or rollout worker~\cite{tensorhub}.

However, we observe that the weight transfers face three fundamental limitations
(\S\ref{sec:motivation}).

\begin{itemize}
  \item \textbf{L1.} A transfer can \textbf{move bytes that the reader does not need}.
  Under tensor parallelism (TP) or expert parallelism (EP), each rollout rank needs only its assigned weight shard, yet a broadcast-based system delivers the full weights to every rollout rank.

  \item \textbf{L2.} A transfer can \textbf{move bytes that did not change across the steps}.
  Only a small fraction of the weights changes per step, because most updates are too small to change a weight's BF16 value~\cite{pulse}. In our experiments across three LLMs, only 0.9\% to 2.2\% of bf16 parameters are changed on average per step, yet the transfer sends the full weights, including the unchanged values.

  \item \textbf{L3.} With DRAM offloading, which is a common practice for training large models, a transfer can \textbf{move bytes that are already in CPU memory through the trainer's GPUs}. Since offloaded shards are in private memory of each trainer host, rollout workers and remote trainer workers cannot access them easily. Therefore, the trainer workers must copy their shards from CPU memory to their GPUs and gather the full tensors before weight transfer.
\end{itemize}

The existing weight transfer approaches cannot resolve all the three limitations. The broadcast-based systems require an invariant communication group and send full tensors to every rank  (facing \textbf{L1}).
The P2P-based systems use a static transfer plan to send shards that each rollout rank needs, and
the store-based systems let rollout workers fetch their shards on demand, but every send or fetch still includes unchanged weights (facing \textbf{L2}). Under offloading, all the three approaches copy the weights from the trainer's private CPU memory to its GPUs before sending them to the rollout workers or publishing them to the store (facing \textbf{L3}).

To address the above limitations, we argue that weight synchronization can be better realized through \emph{weight sharing}, not weight transfer. With a shared weight copy that both engines can access directly without building communication groups or transfer plans in advance, each trainer worker independently writes the updated weights into the copy, and each rollout worker independently reads the weights it needs.

We present \name, a unified weight pool for RL post-training based on a CXL memory pool. A CXL memory pool enables the CPUs and GPUs of multiple hosts to access the same copy of data directly with memory operations. Our insight is that a shared memory pool can serve as both the trainer's offload tier and weight sharing tier (Figure~\ref{fig:overview}(b)). \name stores the weights in a canonical layout  independent of the training parallelism of either engine. For weight synchronization, the trainer updates the weights in place, so each update directly becomes the version that the rollout workers read, and each rollout worker reads only its own shard. For training, the trainer workers on each host prefetch every layer directly from the pool, instead of gathering shards from the other hosts.

\name therefore avoids all the three limitations: each rollout worker reads only its own shard (addressing \textbf{L1}) or only the changed elements (addressing \textbf{L2}), directly from the pool rather than through the trainer's GPUs (addressing \textbf{L3}). The shared copy also isolates training from rollout, so a rollout worker can leave and rejoin the run without involving the trainer, which enables elastic scaling.

We use CXL rather than a network store because of four reasons. \textit{First}, the CXL memory pool is more cost-effective than a network with the same bandwidth. Beluga~\cite{beluga} reports \$210 for a CXL host adapter against \$1,745 for an RDMA NIC with similar bandwidth, and \$5,800 for a CXL switch against \$16,000 for an RDMA switch. \textit{Second}, a CXL memory access has lower latency than a networking access. The CXL memory access is an access to byte-addressable memory, and involves only one host. A network operation, in contrast, involves the NICs of two hosts and a transport protocol between the two NICs, even when the operation is a one-sided RDMA read~\cite{rdmaguidelines}. In our cluster (\S~\ref{sec:eval-method}), GPU accessing a cache-line in CXL memory takes only 1.53$\mu$s, while GPU-initiated RDMA transfer via IBGDA takes 9.64$\mu$s. \textit{Third}, the CXL memory pool isolates training from rollout without the need of an additional copy. With a shared weight copy, each rollout rank reads its shard without the participation of the trainer. A store over the network, in contrast, keeps an additional copy of the weights, either in the memory of the trainer's hosts~\cite{tensorhub} or on separate memory servers~\cite{rollart}, which creates redundancy.
\textit{Fourth}, the CXL memory pool does not require transfer buffers at the endpoints. The network transfer approaches reserve memory buffer at the endpoints: Meta~\cite{ncclx} reports that these buffers consume about 10\,GB of each GPU's memory in Llama~4 pre-training, which is large. By loading weights directly from the CXL pool, the extra transfer buffer is eliminated.

\textbf{Challenges.} However, designing efficient weight sharing on a CXL memory pool faces three challenges.
1)~\textbf{Determining tensor placement:} Making full use of the pool's bandwidth requires weight scattering across memory devices (\S\ref{sec:bg-cxl}), whereas GPU DMA of one tensor requires contiguous addresses. The two requirements are conflicting.
2)~\textbf{Determining the placement of optimizer computation:} Existing offloading systems~\cite{zerooffload,zeroinfinity,fsdp2docs} decide the placement of the optimizer step by locality: they run the optimizer step on the CPU, next to the optimizer state in CPU memory.                                                         This placement is no longer effective in \name because the locality disappears: the CPU, like the GPU, reaches the optimizer state through the CXL link of its host, and GPU memory cannot hold the state. 3)~\textbf{Determining sparse synchronization granularity:} The weights changed in an RL step are few but scattered (\S\ref{sec:motivation}).
Synchronizing the changes at a coarse granularity moves mostly unchanged weights, whereas a fine granularity replaces a contiguous GPU DMA read with thousands of small reads, which is inefficient.

\name overcomes the above challenges and enables efficient weight sharing with the following contributions:
\begin{enumerate}
  \item \textbf{A unified weight pool architecture:} We propose a  unified weight pool: one canonical copy of the weights in a CXL memory pool that serves as both the trainer's offload tier \textit{and} the weight sharing tier.
  \item %
  \textbf{Novel tensor layout on the CXL memory pool.} We interleave tensors across the pool's memory devices by separating the logical layout of the tensors from their physical layout, to fully utilize the CXL bandwidth while keeping each tensor contiguous for GPU copies.
  \item \textbf{Pool-centric training offload:} We optimize the trainer by redesigning the optimizer and tensor gathering, using a pool-centric approach. %
  \item \textbf{Effective sparse weight synchronization:} We analyze the granularity of weight updates, optimize the detection of weight changes, and design a packed element-level change set to support efficient weight sharing with scattered weight changes.
\end{enumerate}

We evaluate \name on multiple hosts sharing a real CXL memory pool (\S\ref{sec:eval}).
For dense weight synchronization, \name reduces the weight synchronization time by 1.1--4.0$\times$ over state-of-the-art (SOTA) weight transfer systems (veRL~\cite{hybridflow}, Miles~\cite{milesp2p}, and RDMA-Store~\cite{tensorhub})
with 400\,Gbps RDMA,
and by 1.3--5.2$\times$ over them with 200\,Gbps RDMA.
For sparse weight synchronization, \name reduces the weight synchronization time by 4.5--7.8$\times$ and 19--109$\times$ over AReaL-DTE~\cite{arealdte} and NeMo-DCR~\cite{nemodcr}, respectively.

\section{Background and Motivation}
\label{sec:background}

\subsection{RL Post-Training}
\label{sec:bg-rl}

RL post-training follows a loop of RL steps~\cite{grpo,deepseekr1}.
In each RL step, (1)~the rollout workers generate responses to a batch of prompts, (2)~the reward workers score them, and (3)~the trainer workers update the weights.
Modern disaggregated systems run the rollout workers and trainer workers on separate  GPUs~\cite{streamrl,rollart,weightbridge} instead of time-sharing one set of GPUs~\cite{hybridflow}.
Each engine therefore holds its own copy of the weights.
After every update, the rollout workers must obtain the new version of the weights from the trainer.
This weight synchronization lies on the critical path and causes a rollout pause,  because a rollout worker cannot generate with partially updated weights~\cite{tensorhub}, and its GPUs idle until the new weights are loaded.

Asynchronous off-policy RL does not remove the rollout pause. Asynchronous RL systems~\cite{areal,laminar,rollart} overlap weight synchronization with computation at the cost of weight staleness: the rollout workers  generate with weights that are one or more updates old. However, a rollout worker still stops generating to load new weight versions.
For example, RollArt~\cite{rollart} suspends rollout before it updates its inference workers, and AReaL-Hex~\cite{arealhex} pauses both rollout and training.
Even under one-step off-policy execution, weight synchronization takes 29.4\% of the RL step time~\cite{ncclm2n}.

\subsection{Memory Offloading}
\label{sec:bg-offload}
\textbf{GPU memory wall.}
The evolution of large models has outpaced the growth of GPU memory, which makes the training state hard to fit in GPU memory~\cite{zerooffload,zeroinfinity,fsdp2docs}.
With mixed-precision Adam~\cite{adam}, a trainer keeps 16 bytes per parameter~\cite{zero}: a BF16 weight and a BF16 gradient for the forward and backward passes, plus an FP32 master weight and two FP32 moments for the optimizer.
For example, even without counting the activations, a 72B-parameter model needs 1.15\,TB for the weights, the gradients, and the optimizer state, which equals the memory of twelve 96\,GB GPUs.

\textbf{Offloading and prefetching.} Memory offloading overcomes GPU memory wall ~\cite{zeroinfinity,fsdp2docs} by keeping the weights, the gradients, and the optimizer state in CPU memory, therefore GPU memory holds only the layers in use.
RL post-training uses offloading as well, for example for a 1T-parameter model on 256 training GPUs~\cite{fabriclib}.
To overlap the weight copies from CPU memory with computation, the trainer \emph{prefetches} layer by layer.
While the GPUs execute layer~$X$, each trainer worker copies its own \emph{shard} of layer~$X{+}1$ to its GPU.
The trainer workers then all-gather the shards into the full layer.
During the backward pass, the trainer fetches the weights of each layer again and copies the gradients of that layer from GPU memory to CPU memory, where the CPU runs the optimizer step~\cite{zerooffload,zeroinfinity,fsdp2docs}.

CPU memory therefore always holds all the weights, and the optimizer produces every new version there.
We call the memory that holds the offloaded state the trainer's \emph{offload tier}.
Each weight synchronization thus starts from the offload tier, not from GPU memory (\S\ref{sec:motivation}).

\subsection{Limitations of Weight Transfer}
\label{sec:motivation}

Existing systems perform weight synchronization as a \emph{weight transfer}, which delivers a copy of the updated weights to the GPU memory of every rollout worker. Weight transfer systems fall into three classes (See \S\ref{sec:intro}): broadcast-based, point-to-point-based, and store-based. We observe three costs of weight transfer and, for each cost, propose a goal that weight synchronization should meet.

\textbf{Cost 1: a transfer moves bytes that the reader does not need.}
Under tensor parallelism (TP) or expert parallelism (EP), each rollout rank, like a trainer worker, holds only a shard of the weights.
However, a broadcast sends the full tensors to every rollout rank in the communication group, and each rollout rank receives the full tensors but keeps only its own shard.
As a result, when TP or EP splits the weights across $N$ rollout ranks, each rank receives about $N$ times the bytes that the rank needs.
Point-to-point-based systems avoid redundant bytes with the transfer plan, but the plan is built once for a fixed set of rollout workers~\cite{fabriclib,weightbridge}.
The plan therefore breaks the isolation between training and rollout: a rollout worker that joins the run or changes its parallelism requires a new plan.
Store-based systems require no plan, because each rollout rank pulls the weights that it needs from the store, but after every update the trainer must publish an additional copy of the weights, held either on separate memory servers~\cite{rollart} or in the CPU memory of the trainer's hosts~\cite{tensorhub}.

\begin{goalbox}\label{goal:shard}
Weight synchronization should let each rollout rank obtain only its own shard of the weights, without breaking the isolation between training and rollout.
\end{goalbox}

\textbf{Cost 2: a transfer moves bytes that did not change.}
Only a small fraction of the weights change per RL step, because most updates to the FP32 master weights are too small to change their BF16 representation, which both training and inference use~\cite{pulse,nemodcr}.
For example, NeMo-DCR~\cite{nemodcr} reports that 0.6--1.2\% of the elements change per RL step across six models with 0.5B to 30B parameters.
A full weight transfer therefore resends $\geq$98.8\% of the elements, whose values the rollout workers already hold.
The changed elements are also scattered, so a transfer cannot skip unchanged data at block granularity: in our measurement of GRPO~\cite{grpo} on a 1.5B model, 0.4\% of the elements change per RL step, yet 83\% of the 4\,KB blocks contain at least one changed element.

A weight transfer can instead send only the changed elements~\cite{pulse,nemodcr,arealdte}, but this \emph{sparse weight synchronization} adds three overheads.
First, because the optimizer updates the weights in place, the trainer must keep a copy of the old weights~\cite{nemodcr} or reconstruct them~\cite{arealdte} to detect the changes.
Second, the changes must be gathered across the trainer workers.
The two engines partition each tensor differently, so the shard of a rollout rank spans the shards of several trainer workers~\cite{nemodcr,arealdte}.
Third, the number of changes varies across synchronizations, so a rollout rank cannot allocate its receive buffer in advance.
The trainer worker therefore first sends this number in an extra communication round~\cite{arealdte}.
Thus, reducing the payload size does not always translate into faster synchronization.
For example, NeMo-DCR~\cite{nemodcr} finds a full weight transfer faster than sparse weight synchronization once network bandwidth exceeds about 200\,Gbps.

\begin{goalbox}\label{goal:changed}
Weight synchronization should send only the changed elements, without overheads that offset the saved bytes.
\end{goalbox}

\textbf{Cost 3: a transfer moves bytes that already reside in CPU memory.}
Under offloading, the updated weights already reside in the trainer's offload tier (\S\ref{sec:bg-offload}), but the rollout workers cannot use these weights directly.
This is because the offload tier is private: each trainer worker keeps only its own shard of every tensor in its own CPU memory.
This memory is not shared with the rollout workers, or with the trainer workers on other hosts.
Therefore, the trainer workers first copy their shards from CPU memory to their GPUs and all-gather the full tensors on the GPUs, before transferring the tensors to the rollout workers.
In fabric-lib~\cite{fabriclib}, this copy and this all-gather account for 57\% of a trainer worker's transfer time for a 1T-parameter model.

\begin{goalbox}\label{goal:copy}
Weight synchronization should let the rollout workers obtain the weights directly from the offload tier, without intermediate data movement.
\end{goalbox}

\textbf{Summary.}
No class of weight transfer systems removes all three costs.
Point-to-point-based and store-based systems avoid the first cost, but at the expense of breaking the isolation or of an additional copy of the weights.
A sparse weight transfer avoids the second cost, but incurs additional overheads that can offset the saved bytes.
No weight transfer system avoids the third cost.

More fundamentally, the three costs share one root cause: existing systems treat the weights as private to the trainer, so the rollout workers can obtain the updated weights only through a weight transfer.
\name removes this root cause and meets the three goals by sharing one copy of the weights between the trainer and the rollout workers (\S\ref{sec:key-ideas}), in memory that the CPUs and GPUs across hosts can address (\S\ref{sec:bg-cxl}).

\subsection{CXL Memory Pooling}
\label{sec:bg-cxl}

Compute Express Link (CXL) is an interconnect standard that attaches memory devices to a host over PCIe lanes and exposes the devices as byte-addressable memory~\cite{cxlintro}.
A CPU accesses CXL memory with ordinary loads and stores, in the same way as the CPU accesses local memory.
A GPU accesses CXL memory by DMA in practice, in the same way as the GPU accesses CPU memory~\cite{cxlccl,beluga}.

An access to CXL memory has low latency, on the scale of hundreds of nanoseconds, like an access to local memory~\cite{octopus}.
An access to CXL memory is also more efficient than a network operation.
This is because the hardware completes an access to CXL memory as an ordinary memory access over the CXL link, without a NIC or a transport protocol.
In contrast, a network operation involves the NICs of two hosts and a transport protocol between the two NICs, even when the operation is a one-sided RDMA read~\cite{rdmaguidelines}.
For example, a 64-byte CPU read through a CXL switch takes 490--600\,ns, against 3,550\,ns over RDMA~\cite{octopus}.
GPUs show the same gap on our pool: a 64-byte GPU read through a CXL switch takes 1.53\,$\mu$s, against 9.64\,$\mu$s over RDMA.

CXL memory pooling lets several hosts access the same memory devices.
We refer to such a set of devices as a \emph{pool}.
A pool is either partitioned among the hosts~\cite{pond} or shared, in which case the hosts map the same memory at the same time.
Existing systems use a shared pool for the key-value (KV) cache of LLM serving~\cite{tract,beluga}, CPU MPI communication~\cite{cmpi}, and GPU collective communication~\cite{cxlccl}, and \name uses a shared pool as well.

\begin{figure}[t]
  \centering
  \includegraphics[width=\linewidth]{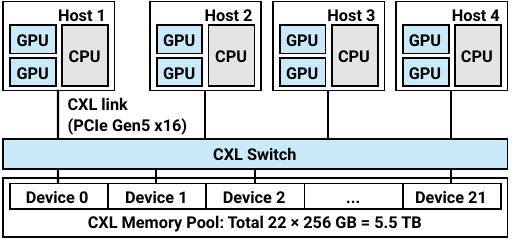} %
  \caption{The CXL memory pool that \name uses. A GPU accesses the pool via DMA through the CXL link of its host.}
  \label{fig:cxl-hw}
\end{figure}

A CXL switch connects the hosts and the CXL memory pool, a topology that CXL~2.0 introduces~\cite{cxlintro}.
Each host connects to the switch with one CXL link (e.g., PCIe Gen5 x16), and all CPUs and GPUs of the host access the pool through this link.

A shared pool is exposed to each host as a DAX device, and a process maps the DAX device directly into its address space to access the pool.
The memory region of a shared pool concatenates the memory devices.
For example, the pool that we use (Figure~\ref{fig:cxl-hw}) concatenates 22 devices of 256\,GB each into one region of 5.5\,TB.
Concurrent accesses to one device share the bandwidth of that device~\cite{cxlccl}, whereas accesses to different devices proceed in parallel.
Table~\ref{tab:cxl-bw} shows this behavior on our pool.
One device delivers 26\,GB/s in total, regardless of whether one GPU or eight GPUs on four hosts read the device.
In contrast, eight GPUs on four hosts that read eight different devices, one per GPU, receive 134\,GB/s in total, 5$\times$ the bandwidth of one device.

\begin{table}[t]
  \centering
  \footnotesize
  \caption{Total read bandwidth of GPUs from our pool, by the devices that hold the data. Concurrent reads of one device share the bandwidth of that device.}
  \label{tab:cxl-bw}
  \footnotesize
  \begin{tabular}{@{}llr@{}}
    \toprule
    Readers & Devices that hold the data & GB/s \\
    \midrule
    1 GPU on 1 host   & 1 device               & 26.1 \\
    8 GPUs on 4 hosts & 1 device               & 26.2 \\
    8 GPUs on 4 hosts & 4 devices, one per host & 105 \\
    8 GPUs on 4 hosts & 8 devices, one per GPU & 134 \\
    \bottomrule
  \end{tabular}
\end{table}

\section{Key Ideas in \name}
\label{sec:key-ideas}

Our key idea is a \emph{unified weight pool}: one copy of the weights in a shared CXL memory pool (\S\ref{sec:bg-cxl}) that serves as both the trainer's offload tier and the weight sharing tier between the trainer and the rollout workers.
As the offload tier, the pool replaces the private CPU memory of each trainer host: the trainer keeps its offloaded weights in the pool and updates these weights in place.
As the weight sharing tier, the pool makes the same weights accessible to both the trainer and the rollout workers, so each update reaches the rollout workers without a weight transfer.

The pool stores the weights in a \emph{canonical layout}, which is independent of the parallelism of either engine. In this layout, each tensor is stored in full under its checkpoint name and shape (e.g., as in a Hugging Face checkpoint), and both training and inference engines already load the model from this layout.
In \name, the shared copy itself has this layout, so a trainer worker writes its shard of a tensor and a rollout rank reads its own shard of the same tensor, and neither engine needs to know the parallelism of the other.

\begin{figure}[t]
  \centering
  \includegraphics[width=\linewidth]{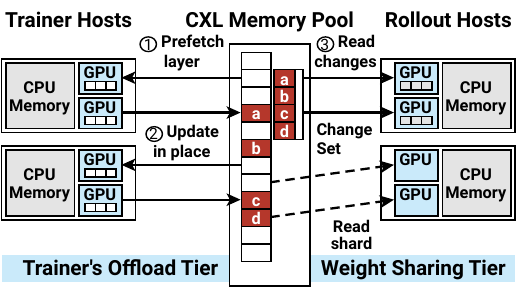} %
  \caption{Workflow of \name in one RL step.  Red cells are the elements that changed in the latest update.}
  \label{fig:workflow}
\end{figure}

Figure~\ref{fig:workflow} shows the workflow of \name in one RL step, which consists of training and weight synchronization.
For training, \circled{1}~the trainer workers on each host prefetch every layer from the pool to their GPUs during the forward and backward passes, instead of all-gathering the shards of that layer across the network.
\circled{2}~In the optimizer step, each trainer worker then updates its shard of every tensor in place in the pool, and records the changed elements as a \emph{change set}.
For weight synchronization, \circled{3}~each rollout rank reads only its own shard (for dense weight synchronization) or the change set (for sparse weight synchronization) from the pool.

Because the weights are no longer private to the trainer, \name removes the three costs of weight transfer and meets the three goals of \S\ref{sec:motivation}.
With the pool as the offload tier, the rollout ranks read the updated weights directly from the offload tier, so no additional copy of the weights is transferred over the network (Goal~\ref{goal:copy}).
With the canonical layout, each rollout rank reads only its own shard, without a transfer plan (Goal~\ref{goal:shard}).
The trainer takes no part in this read, which preserves the isolation between training and rollout and supports elastic scaling: a rollout worker that joins the run or changes its parallelism requires no change on the trainer.
Finally, a rollout rank reads only the changed elements, without the overheads of a sparse weight transfer (Goal~\ref{goal:changed}).
The optimizer step reads the old weights from the pool and writes the new weights back, so \name finds the changed elements without an additional copy or a reconstruction of the old weights.
A rollout rank then reads the changed elements directly from the pool, without a gather across the trainer workers or an extra communication round for the varying size of the receive buffer.

\textbf{Challenges.} Designing efficient weight sharing over the CXL memory pool introduces three challenges (\S\ref{sec:design}):
\begin{itemize}
\item \textbf{Determine tensor placement:} The shared CXL memory pool is built with aggregated memory devices, and concurrent accesses to one device are limited to the bandwidth of that single device~\cite{cxlccl}. Therefore, full use of the pool's bandwidth requires spreading the weights across the devices. However, GPU DMA of one tensor requires contiguous addresses. A tensor placement strategy is required to fully utilize the CXL bandwidth while keeping each tensor contiguous for efficient GPU DMA.
\item \textbf{Determine optimizer computation placement:} Existing offloading systems~\cite{zerooffload,zeroinfinity,fsdp2docs} run the optimizer on the CPU, next to the optimizer state in the CPU memory, to avoid frequent data transfers between the CPU and the GPU. However, this placement is no longer effective when the CXL pool, rather than the CPU memory, is the offload tier. The pool changes the topology and thus the data path to the optimizer state: the state is no longer next to the CPU, and the CPU, like the GPU, reaches the state through the CXL link of its host.
\item \textbf{Determine sparse synchronization granularity:} We observe that the weights changed in a step are often few but scattered.
Synchronizing the changes at a coarse granularity (e.g., a 4\,KB block) therefore moves mostly unchanged weights, whereas synchronizing at a finer granularity (e.g., an element) replaces the one contiguous GPU DMA read of a tensor with thousands of single-element reads, which are inefficient to transfer.
\end{itemize}

\name addresses these challenges with tensor placement interleaving (\S\ref{sec:design-placement}), pool-centric training offload (\S\ref{sec:design-training}), and a packed element-level change set (\S\ref{sec:design-sparse}).

\section{\name Design}
\label{sec:design}

\subsection{Tensor Placement Interleaving}
\label{sec:design-placement}

In the canonical layout (\S\ref{sec:key-ideas}), each tensor is one contiguous range at a fixed offset, so every access to a tensor or to a shard of a tensor is one CUDA memcpy (DMA copy).
However, full use of the pool's bandwidth requires interleaving the weights across the memory devices.
A shared CXL memory pool concatenates its memory devices (\S\ref{sec:bg-cxl}), so each device holds one contiguous range of physical addresses.
If the canonical layout occupied one contiguous range of physical addresses, all tensors would lie on one device or a few devices, and all concurrent accesses to the weights would share the bandwidth of those devices (Table~\ref{tab:cxl-bw}). We therefore have two requirements: tensor placement must be interleaved across the memory devices, yet keep each tensor in one contiguous range of the addresses that the engines access. Of the two straightforward options, each meets only one of these requirements.

\begin{figure}[t]
  \centering
  \includegraphics[width=\linewidth]{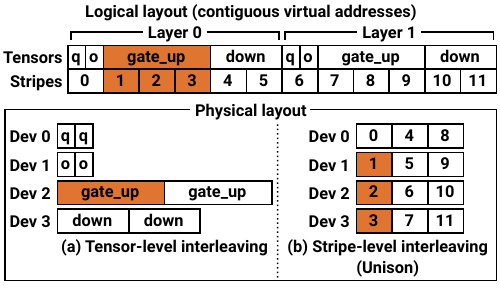} %
  \caption{Tensor placement on four memory devices. (a) Tensor-level interleaving puts the large tensor of every layer on one device. (b) Stripe-level interleaving spreads a tensor across devices but keeps it contiguous in the logical layout. }
  \label{fig:placement}
\end{figure}

\textbf{Tensor-level interleaving} places tensor~$j$ on device $j \bmod D$ of the $D$ devices, so each tensor stays contiguous.
However, it fails to balance the accesses across the devices.
Tensor sizes are highly skewed, and every layer repeats the same sequence of tensors.
The large tensors of all layers can therefore fall on the same few devices (Figure~\ref{fig:placement}a).
For example, Qwen3-30B-A3B has 11 tensors per layer, and our pool has 22 devices.
Its expert tensors then fall on 4 devices, which hold 95\% of the bytes and limit the bandwidth of concurrent accesses.

\textbf{Stripe-level interleaving} removes this memory bytes imbalance.
It cuts the canonical layout into fixed-size stripes and places consecutive stripes on different devices.
Every device then holds about the same number of bytes, regardless of the tensor sizes (Figure~\ref{fig:placement}b).
However, striping the addresses that the engines access would split each tensor into non-contiguous pieces, which causes two drawbacks:
First, a shard would then take several DMA copies, and the frameworks would have to change how they load the weights.
Second, a strided shard that crosses a stripe boundary could no longer be read with one strided copy either.

\textbf{Logical and physical tensor layouts.}
To meet both requirements, \name adopts stripe-level interleaving but separates the \emph{logical layout} of the tensors from their \emph{physical layout} on the memory devices (Figure~\ref{fig:placement}b).
The logical layout places the canonical layout in one contiguous range of virtual addresses, so each tensor is contiguous in virtual addresses.
The physical layout cuts this range into stripes of $S$ bytes and places stripe~$i$ on device $d(i)$, at offset $o(i)$:
\begin{equation}
  d(i) = i \bmod D, \qquad o(i) = \lfloor i/D \rfloor \cdot S.
  \label{eq:stripe}
\end{equation}
Therefore, every device holds the same number of stripes regardless of the tensor sizes.

\name defines the mapping from the logical layout to the physical layout and delegates the address translation to the GPU driver and the hardware.
\name reserves one contiguous range of virtual addresses and maps each stripe to its logical address in this range, with one \texttt{mmap} per stripe.
When \name registers the range with \texttt{cudaHostRegister}, the GPU driver pins the pages of the range and maps them into the GPU page table.
The GPU MMU then translates each DMA address to a physical address on the device that holds the stripe.
Each tensor therefore remains one contiguous virtual range, so an access to a tensor is still one DMA copy, even when the tensor spans several devices.

\name uses 16\,MB stripes. With 16\,MB stripes, the most loaded device holds at most 1\% more bytes than the average device for each model.
Smaller stripes need more mappings: with 8\,MB stripes, the 72B model would need 65K mappings, nearly the default limit of \texttt{vm.max\_map\_count}, which we cannot adjust in some clusters.

\begin{figure}[t]
  \centering
  \includegraphics[width=0.95\linewidth]{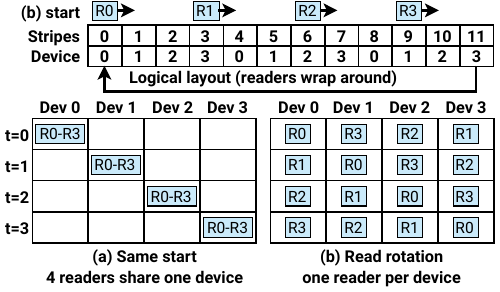} %
  \caption{Read rotation with four rollout ranks (R0--R3) on four devices; each rank reads one stripe per step~$t$. (a) Ranks that start together share one device. (b) Rank~$r$ starts at stripe~$3r$ and wraps around, so each device serves one rank.}
  \label{fig:rotation}
\end{figure}

\textbf{Read rotation.} Stripe-level interleaving balances the bytes, but not the accesses.
Readers that copy the same tensors in the same order still share one device at a time (Figure~\ref{fig:rotation}a).
Such readers are common in \name.
They include the rollout ranks that hold the same shard in different rollout workers, and the trainer workers that prefetch the same layer (\S\ref{sec:design-training}).

\name separates such readers by staggering their starts, which we call \emph{read rotation}.
When $R$ readers read the same $T$ bytes, reader~$r$ starts at the tensor that holds byte $\lfloor rT/R \rfloor$ and wraps around (Figure~\ref{fig:rotation}b).
Each reader derives its start from its own index, so the readers need no coordination.
On our pool, read rotation raises the total bandwidth of eight GPUs that read the same data across the 22 devices from 95.3 to 120\,GB/s.
\name applies read rotation to the rollout reads and the layer prefetches of the trainer, not to the optimizer write-back, because each trainer worker writes only its own shard of each tensor, so no two trainer workers access the same bytes.

\subsection{Pool-Centric Training Offload}
\label{sec:design-training}

\begin{figure}[t]
  \centering
  \includegraphics[width=\linewidth]{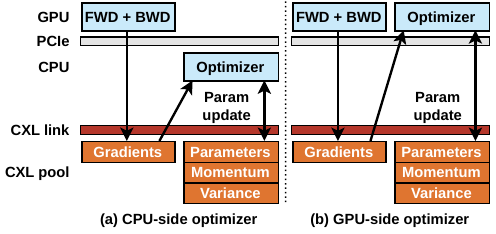}
  \caption{Data path of an optimizer step with states in CXL pool. A GPU reaches the pool through PCIe and the CXL link of its host. (a) A CPU-side optimizer reads the gradients and the optimizer state (the FP32 master weights, momentum, and variance) across the CXL link and writes the state back across the same link. (b) A GPU-side optimizer, which \name uses, moves the same data across the same CXL link.}
  \label{fig:opt-datapath}
\end{figure}

Existing offloading systems~\cite{zerooffload} run the optimizer step on the CPU, next to the optimizer state in CPU memory. We refer to this placement as the \emph{CPU-side optimizer} (Figure~\ref{fig:opt-datapath}a).
This placement keeps the traffic of the optimizer state (FP32 master weights, momentum, and variance) between the CPU and its memory.
Only the BF16 weights and gradients cross the PCIe link of the GPU.
In the pool, however, this advantage disappears.
The CPU, like the GPU, reaches the optimizer state through the CXL link of its host (\S\ref{sec:bg-cxl}).
Every byte that the step reads or writes therefore crosses this link, whichever processor runs the step.
On our platform, the CPU and the GPU read one memory device of the pool at the same 26\,GB/s.

\textbf{GPU-side optimizer.} \name therefore runs the optimizer step on the trainer GPUs and streams the optimizer state through GPU memory (Figure~\ref{fig:opt-datapath}b).
Specifically, each trainer worker holds a shard of every weight tensor, and packs these shards, in order, into chunks of a fixed number of elements.
For each chunk, the trainer worker copies the master weights, the two Adam moments, and the accumulated gradients from the pool to its GPU, runs the optimizer kernel on the chunk, and writes the master weights and the moments back to the pool in place.
Three CUDA streams overlap the copy to the GPU, the kernel, and the copy back of consecutive chunks.
As a result, GPU memory holds only a few chunks at a time, and the copies set the time of the step.
The gradient accumulators also stay in the pool, because GPU memory cannot hold them either: for the 72B model, the accumulators of one trainer worker take 72.7\,GB.
For every micro-batch after the first, the GPU reads the running sum from the pool, adds the new gradients, and writes the sum back. We measure that, for the 30B model,  the CPU-side optimizer step is 1.06$\times$ slower  than the GPU-side step with the optimizer state in the pool, demonstrating that the CPU-side optimizer loses its advantage in the pool.

Our CXL switch, XConn XC50256~\cite{xconnhybrid}, is a hybrid CXL/PCIe switch, which further favors the GPU-side optimizer: with XConn's Ultra IO Transformer, a GPU attached to the switch accesses the pool over only CXL link, without the root complex of its host~\cite{xconnuiot}.
In practice, we use the conservative topology of \mbox{\S\ref{sec:bg-cxl}}, in which every GPU reaches the pool through the root complex and the CXL link of its host.

\textbf{Chunk-fused optimizer step.} The optimizer step includes multiple operations: gradient clipping, the AdamW update of the master weights and the moments, the BF16 cast of the new master weights, and the weight comparison that records the change set (\S\ref{sec:design-sparse}).
A CPU-side optimizer runs each operation as a separate pass over the whole shard: the fused AdamW of PyTorch first updates every tensor of the shard, and the BF16 cast then reads every master weight again.
For each parameter, the AdamW pass reads 16 bytes from the pool (the master weight, the gradient, and the two moments) and writes 12 bytes (the master weight and the two moments) back, and the BF16 cast pass then reads the 4-byte master weight from the pool again and writes the 2-byte BF16 weight.
In total, a CPU-side optimizer step introduces 6 bytes of extra traffic per parameter to the pool.
In contrast, \name fuses every operation of the optimizer step on a chunk while the chunk is staged in GPU memory, so the step reads each element of the optimizer state from the pool and writes it back exactly once.
We refer to this execution as \emph{chunk fusion}.
With chunk fusion, the BF16 cast reads the master weight from GPU memory and writes only the 2-byte BF16 weight. Chunk fusion introduces only 2 bytes of extra traffic per parameter to the pool, 67\% less than a CPU-side optimizer step.

\textbf{Multicast through the pool.} Reading every layer from the pool removes the all-gather across the network.
Yet if every trainer worker read each full layer, the CXL link of a host would carry the layer once per GPU.
To avoid this traffic amplification, \name instead reads each layer once per host.
Each GPU of the host reads a different part of the layer, and the GPUs exchange their parts, as hierarchical collectives do within a node~\cite{nccl}.
The gradients take the reverse path.
The GPUs of a host reduce-scatter the gradients within the host, and the hosts exchange the partial sums through the pool once per step instead of over the network.

\subsection{Sparse Weight Synchronization}
\label{sec:design-sparse}

\begin{figure}[t]
  \centering
  \includegraphics[width=\linewidth]{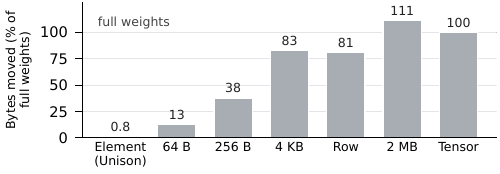}
  \caption{Bytes moved per weight synchronization when the changes are tracked at each granularity, as a percentage of the full weights. An entire block is moved if it contains a changed element.}
  \label{fig:granularity}
\end{figure}

Sparse weight synchronization must choose the granularity at which the changes are tracked and read.
A coarse granularity keeps the reads large but moves unchanged bytes, whereas a fine granularity moves only the changes in many small reads.
The better choice depends on how the changed elements are distributed.
Figure~\ref{fig:granularity} shows that every granularity coarser than an element moves many times the bytes of element granularity, because the changed elements are scattered rather than clustered.
Shared memory tracks changes per 64-byte cache line (12.6\% of the full weights, 16$\times$ element granularity) or per 4\,KB page (83\%).
Tracking per embedding row, as recommendation systems do~\cite{checknrun,ekko,quickupdate}, moves 81\%.
Blocks of 2\,MB move 111\% of the full weights because nearly every block is dirty and each tensor pads to whole blocks.
\name therefore tracks the changes at element granularity.

\textbf{Change detection in the optimizer step.}
\name compares the old and the new value of every weight inside the optimizer step, not during weight synchronization (\S\ref{sec:motivation}).
Chunk fusion already holds both values in GPU memory.
\name therefore needs neither a copy of the old weights~\cite{nemodcr} nor their reconstruction~\cite{arealdte}, and it reads the pool only once.
The optimizer step casts the master weights of a chunk to BF16 before and after the AdamW update and compares the two bit patterns, so the change set is lossless.
\name marks each changed element in a flag array on the GPU and keeps its latest BF16 value there.
It accumulates the flags across optimizer steps and compacts them into the change set once per weight synchronization, so the optimizer step never waits for the compaction.

\textbf{Packed element-level change set.}
Moving fewer bytes makes sparse weight synchronization faster than a dense read only if the reads remain efficient.
On the pool, reading the changed elements in place would split the read of each tensor into thousands of small accesses, whose cost depends on their number rather than on the bytes they move~\cite{cudabestpractices}.
\name therefore packs the element-level changes, so that the reads from the pool remain large and contiguous.
The change set of each trainer worker consists of two dense arrays in the pool: the indices of the changed elements of its shard and their new BF16 values.
A rollout rank reads each array with one DMA copy and scatters the values into its weights in GPU memory, where non-adjacent accesses are cheap.
\name thus moves the scatter from the CXL link to GPU memory.

We design the \textbf{encoding} to minimize the bytes of the change set.
Each changed element takes 4 bytes, a 16-bit index and the BF16 value.
\name divides each shard into tiles of 65,536 consecutive elements and stores the changed elements tile by tile.
A count array in the pool holds the number of changed elements of every tile, so the position of an element gives its tile and the 16-bit index gives its offset within the tile.
The tile is a unit of addressing, not of tracking.
At the density that we measure on the three models (0.9--2.2\% of the elements), this encoding is 1.9--3.9$\times$ smaller than a bitmap of all elements with the changed values.
The counts also give a rollout rank the size of every change set, so the rank sizes its buffers without a message from the trainer.

\textbf{Reading the change set.}
Each rollout rank reads the change sets of all trainers and keeps the entries in its own shard.
It computes the canonical position of every entry from the shard boundaries of the trainer workers.
It then writes the entries of its TP or EP shard in place with one scatter per tensor, including fused tensors such as the QKV projection.
Splitting the change set per rollout rank would make the trainer depend on the parallelism of every rollout worker, as a transfer plan does. The canonical layout removes this dependency (Goal~\ref{goal:shard}).
The extra reads are small. Under 4-way TP, a rollout rank keeps about a quarter of the entries that it reads, but the change set holds only about 1--2\% of the elements.

\subsection{More Implementation Details}
\label{sec:impl}

\name extends three interfaces: veRL's~\cite{hybridflow} FSDP2 training engine offloads the optimizer state to the pool (\S\ref{sec:design-training}), veRL's checkpoint engine writes the weights and their change sets there, and vLLM's~\cite{vllm} weight transfer engine reads them.
For dense weight synchronization, we reuse \texttt{load\_weights} (the standard API of vLLM and SGLang~\cite{sglang}), which keeps weight fusion and quantization.
\name changes neither the RL algorithm nor the inference, so another RL post-training framework needs only these extensions.

\section{Evaluation}
\label{sec:eval}

We answer questions:
(1)~How much does \name shorten weight synchronization and the RL step (\S\ref{sec:eval-e2e})?
(2)~What makes weight synchronization faster (\S\ref{sec:eval-sync})?
(3)~What does each training optimization add (\S\ref{sec:eval-train})?
(4)~Can \name support elastic scaling (\S\ref{sec:eval-elastic})?
(5)~How much pool memory does \name use (\S\ref{sec:eval-memory})?
(6)~Does \name preserve training quality (\S\ref{sec:eval-quality})?
(7)~Is CXL more cost-effective than RDMA (\S\ref{sec:eval-cost})?

\begin{figure*}[t]
  \centering
  \includegraphics[width=\linewidth]{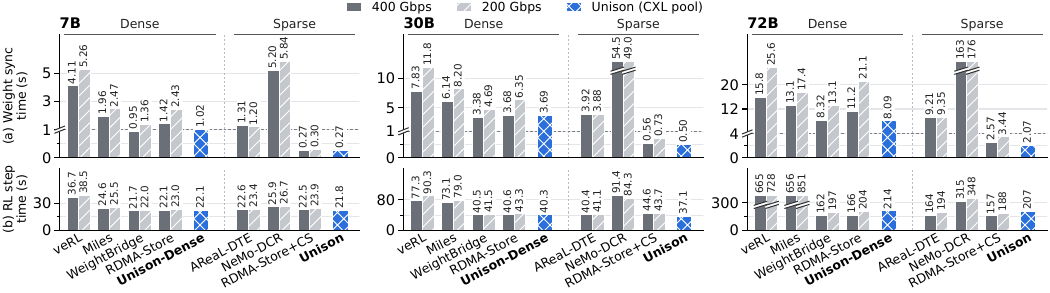}
  \caption{Weight sync time (a) and RL step time (b) of the dense and the sparse systems. A baseline has two bars (400\,Gbps NIC and 200\,Gbps NIC); \name-Dense and \name use no NIC bandwidth and have one bar each.}
  \label{fig:eval-e2e}
\end{figure*}

\subsection{Methodology}
\label{sec:eval-method}

\textbf{Platform.}
We evaluate \name on four hosts, each with 72 Intel Xeon 6960P CPU cores, 2 NVIDIA RTX PRO 6000 Blackwell GPUs (96\,GB each), and 512\,GB of DRAM.

\textbf{CXL memory pool.}
The four hosts share one \emph{real CXL} memory pool through one XConn XC50256~\cite{xconnhybrid} CXL switch, with one PCIe Gen5 x16 CXL link per host.
Behind the CXL switch, the pool is composed of 22 memory devices of 256\,GB each, 5.5\,TB in total.
We disable Data Direct I/O (DDIO)~\cite{ddio} so that GPU accesses to the pool avoid the CPU cache, and we set the pool's address space as non-cacheable.

\textbf{Network.}
Within one host, the two GPUs and one NVIDIA ConnectX-8 NIC port connect to one PCIe switch.
We run the weight transfer baselines at NIC speeds of both 400\,Gbps (the default) and 200\,Gbps (manually limited).
200\,Gbps NICs are commonly used for inter-node communication in LLM clusters~\cite{streamrl,beluga}.
We limit the NIC port from 400\,Gbps to 200\,Gbps by renegotiating the link speed with \texttt{ethtool}.
The limit takes effect in the physical layer of the link, as in prior work~\cite{irn,eqds,oscar}, and therefore adds no software overhead and does not change congestion control or flow control.
We repeat the experiments of \S\ref{sec:eval-e2e}--\S\ref{sec:eval-elastic} at 200\,Gbps and change nothing else.
Note that \name uses only the CXL pool end to end and no NIC bandwidth.
Table~\ref{tab:eval-bw} compares the aggregate bandwidth of the NIC ports with that of the CXL links.

\begin{table}[t]
  \centering
  \footnotesize
  \caption{Aggregated bandwidth across different hosts over 400\,Gbps RDMA, 200\,Gbps RDMA, and CXL pool.}
  \label{tab:eval-bw}
  \footnotesize
  \footnotesize
  \begin{tabular}{@{}l*{3}{w{r}{3.5em}@{\,/\,}w{l}{3.5em}}@{}}
    \toprule
            & \multicolumn{2}{c}{400\,Gbps RDMA} & \multicolumn{2}{c}{200\,Gbps RDMA} & \multicolumn{2}{c}{CXL pool} \\
    \cmidrule(lr){2-3} \cmidrule(lr){4-5} \cmidrule(l){6-7}
    (GB/s)  & Total & Per host & Total & Per host & Total & Per host \\
    \midrule
    4 hosts & \textbf{196}  & 49.0 & \textbf{98.0} & 24.5 & \textbf{134}  & 33.6 \\
    2 hosts & \textbf{98.1} & 49.1 & \textbf{48.8} & 24.4 & \textbf{80.6} & 40.3 \\
    1 host  & \textbf{49.2} & 49.2 & \textbf{24.7} & 24.7 & \textbf{40.7} & 40.7 \\
    \bottomrule
  \end{tabular}
\end{table}

\textbf{Models and Workload.}
We test RL post-training on three models: DeepSeek-R1-Distill-Qwen-7B~\cite{deepseekr1} (``7B''), Qwen3-30B-A3B~\cite{qwen3} (``30B''), and Qwen2.5-72B-Instruct~\cite{qwen25} (``72B'').
We train on MATH-500~\cite{math500} with GRPO~\cite{grpo} and a rule-based reward, with a batch size of 128, 64, and 32 for 7B, 30B, and 72B, respectively.

\textbf{RL Configuration.}
For RL post-training, we use two hosts for training and two for rollout.
Training uses FSDP2~\cite{fsdp2docs} with a degree of 4.
Rollout uses a tensor-parallelism degree of 2 on 7B and 72B, and a tensor- and expert-parallelism degree of 2 on 30B.
With memory offloading, the trainer offloads the weights and the optimizer state (the \emph{trainer state}).

\textbf{Baselines.}
For dense weight synchronization, we compare \name-Dense with four state-of-the-art weight transfer systems (\S\ref{sec:motivation}): veRL~\cite{hybridflow} (broadcast-based), Miles~\cite{miles,milesp2p} (point-to-point-based), WeightBridge~\cite{weightbridge} (SOTA point-to-point-based), and RDMA-Store (store-based).
\name-Dense is \name without supporting sparse weight synchronization, so every rollout rank reads its full shard.
We build RDMA-Store following the design of TensorHub~\cite{tensorhub} for fully disaggregated architectures: the rollout ranks read the weights from the CPU memory of the trainer hosts with one-sided RDMA reads. We further build RDMA-Store+CS on top of RDMA-Store to support the weight change set to serve sparse weight synchronization.
RDMA-Store+CS uses \name's change set mechanism: the trainer finds the changed elements in the optimizer step (rather than during weight synchronization), and the rollout ranks read the change set with one-sided RDMA reads.
For sparse weight synchronization, we compare \name with the existing sparse systems AReaL-DTE~\cite{arealdte} and NeMo-DCR~\cite{nemodcr}, and with RDMA-Store+CS.
veRL and Miles use their own trainer code with a CPU-side optimizer.
WeightBridge, RDMA-Store, AReaL-DTE, and NeMo-DCR use our trainer code with the GPU-side optimizer and the trainer state in CPU memory, the fastest trainer configuration that we measured (\S\ref{sec:eval-train}).

\textbf{Metrics.}
We measure \textbf{weight synchronization time} (\emph{weight sync time}), \textbf{trainer stall} for weight synchronization, \textbf{RL step time}, and \textbf{training step time}.
We report the median of each metric over three RL steps per run, after two warm-up weight synchronizations.

\subsection{End-to-End Performance}
\label{sec:eval-e2e}

\textbf{Weight sync time for dense synchronization.} Figure~\ref{fig:eval-e2e}(a).

\underline{\name-Dense vs.\ 400\,Gbps RDMA.}
\name-Dense's weight sync time is 2.0--4.0$\times$, 1.6--1.9$\times$, and 1.0--1.4$\times$ shorter than those of veRL (broadcast-based), Miles (point-to-point-based), and RDMA-Store (store-based), respectively.
At 400\,Gbps, although the bandwidth of the network is higher than that of the pool (Table~\ref{tab:eval-bw}), the \name-Dense's gain over the baselines comes from moving fewer bytes: veRL, Miles, and RDMA-Store move 1.78$\times$, 1.27$\times$, and 1.03--1.36$\times$ \name-Dense's bytes, respectively (\S\ref{sec:eval-sync}).
Compared with WeightBridge (SOTA p2p-based), \name-Dense's weight sync time is 7--9\% longer for 7B and 30B and 3\% shorter for 72B: WeightBridge sends BF16 (rather than FP32) weights and moves half of \name-Dense's bytes, but its rollout ranks wait while its trainer workers copy the weights from CPU memory to GPU memory and convert them to BF16 (\S\ref{sec:eval-sync}).

\underline{\name-Dense vs.\ 200\,Gbps RDMA.}
\name-Dense has the shortest weight sync time compared to all baselines: 3.2--5.2$\times$, 2.1--2.4$\times$, 1.7--2.6$\times$, and 1.3--1.6$\times$ shorter than those of veRL, Miles, RDMA-Store, and WeightBridge, respectively.
Halving the NIC speed lengthens the weight sync time of the four baselines by 1.3--1.9$\times$, because their weight transfer is bound by the NIC speed.
\name-Dense uses no NIC bandwidth, so the NIC speed does not affect its weight sync time.

\textbf{Weight sync time for sparse synchronization.} See Figure~\ref{fig:eval-e2e}(a).

\underline{\name vs.\ 400\,Gbps RDMA.}
\name's weight sync time is up to 7.8$\times$, 109$\times$, and 1.24 $\times$ shorter than those of AReaL-DTE, NeMo-DCR, and RDMA-Store+CS respectively. The main reason that \name outperforms  AReaL-DTE and NeMo-DCR  is that AReaL-DTE and NeMo-DCR find the changed elements during the weight synchronization, whereas \name finds them in the optimizer step (\S\ref{sec:eval-sync}).
\name outperforms RDMA-Store+CS, even if RDMA-Store+CS uses the same change set mechanism of \name, because the change set size is small and the CXL access latency is shorter than RDMA networking latency.

\underline{\name vs.\ 200\,Gbps RDMA.}
\name has the shortest weight sync time of all sparse systems: 4.5--7.7$\times$, 22--98$\times$, and 1.1--1.7$\times$ shorter than those of AReaL-DTE, NeMo-DCR, and RDMA-Store+CS, respectively.
Halving the NIC speed lengthens the weight sync time of the baselines by up to 1.3$\times$ but does not affect \name.

\textbf{RL step time for dense synchronization.} Figure~\ref{fig:eval-e2e}(b).

\underline{\name-Dense vs.\ 400\,Gbps RDMA.}
\name-Dense's RL step time is 1.7--3.1$\times$ and 1.1--3.1$\times$ shorter than veRL's and Miles's, respectively, for all three models.
\name-Dense outperforms veRL and Miles because of the inefficiency of CPU-side optimizer used in their own trainers.
\name-Dense's RL step time is within 2\% of WeightBridge's and RDMA-Store's for 7B and 30B, but 29--32\% longer for 72B.
For 72B, the training step is bound by the all-gathers of the weights and the reduce-scatters of the gradients across hosts and by reading the trainer state  from the offload tier in the optimizer step, and \name-Dense has less bandwidth for both: the pool's bandwidth is lower than the NIC's (80.6\,GB/s vs.\ 98.1\,GB/s, Table~\ref{tab:eval-bw}), and a host reads the trainer state more slowly from the pool than from CPU memory (40.3\,GB/s vs.\ 55.5\,GB/s per host).

\underline{\name-Dense vs.\ 200\,Gbps RDMA.}
\name-Dense's RL step time is 1.7--3.4$\times$ and 1.2--4.0$\times$ shorter than veRL's and Miles's, respectively, for all three models.
\name-Dense's RL step time is similar to those of WeightBridge and RDMA-Store (within $-$7\% to +9\%).
Halving the NIC speed lengthens the RL step time of WeightBridge and RDMA-Store by 1.02--1.23$\times$, because the lower NIC bandwidth slows their all-gathers and reduce-scatters over the network, whereas it does not affect \name-Dense's RL step time.

\textbf{RL step time for sparse synchronization.} Figure~\ref{fig:eval-e2e}(b).

\underline{\name vs.\ 400\,Gbps RDMA.}
For 7B and 30B, \name's RL step time is 1.2--2.5$\times$, 1.04--1.09$\times$, and 1.03--1.20$\times$ shorter than those of NeMo-DCR, AReaL-DTE, and RDMA-Store+CS, respectively.
For 72B, \name's RL step time is 1.5$\times$ shorter than NeMo-DCR's, but 1.26$\times$ and 1.32$\times$ longer than AReaL-DTE's and RDMA-Store+CS's, respectively.
As with \name-Dense, the lower bandwidth of the pool causes \name's longer RL step time for 72B.

\underline{\name vs.\ 200\,Gbps RDMA.}
For 7B and 30B, \name's RL step time is 1.2--2.3$\times$, 1.07--1.11$\times$, and 1.10--1.18$\times$ shorter than those of NeMo-DCR, AReaL-DTE, and RDMA-Store+CS, respectively.
For 72B, \name's RL step time is 1.7$\times$ shorter than NeMo-DCR's, but 1.07$\times$ and 1.10$\times$ longer than AReaL-DTE's and RDMA-Store+CS's, respectively.
Although the bandwidth of the pool is higher than that of the 200\,Gbps NIC (Table~\ref{tab:eval-bw}), reading the trainer state from the pool in the optimizer step is still slower than reading it from CPU memory, so \name performs worse than AReaL-DTE and RDMA-Store+CS for 72B.

\subsection{Weight Synchronization Breakdown}
\label{sec:eval-sync}

\name-Dense achieves Goals~\ref{goal:shard} and~\ref{goal:copy}. \name, which also supports sparse weight synchronization, achieves Goal~\ref{goal:changed}.

\textbf{Trainer stall (Goal~\ref{goal:copy}).}
\name-Dense nearly removes the trainer stall (only 0.05--0.09\,s across the three models, Table~\ref{tab:eval-e2e}), because the optimizer step writes the new weights into the pool, the trainer's offload tier, so the trainer workers send no weights during weight synchronization.
For 72B, \name-Dense stalls the trainer for only 0.07\,s, while veRL, Miles, and WeightBridge stall it for 6.79--15.7\,s at 400\,Gbps and 11.0--25.5\,s at 200\,Gbps, because their trainer workers send the weights over the network after the weights are updated in the optimizer step.

\begin{table}[t]
  \centering
  \footnotesize
  \caption{Trainer stall (s) of the dense and the sparse systems. Lower is better. \name-Dense has the shortest trainer stall.}
  \label{tab:eval-e2e}
  \footnotesize
  \begin{tabular}{@{}lrrrrrr@{}}
    \toprule
    & \multicolumn{3}{c}{400\,Gbps} & \multicolumn{3}{c@{}}{200\,Gbps} \\
    \cmidrule(lr){2-4} \cmidrule(l){5-7}
    System & 7B & 30B & 72B & 7B & 30B & 72B \\
    \midrule
    veRL                 & 3.78  & 7.62  & 15.7  & 5.10  & 11.7  & 25.5  \\
    Miles                & 1.94  & 6.12  & 13.1  & 2.45  & 8.18  & 17.4  \\
    WeightBridge         & 0.321 & 2.15  & 6.79  & 0.322 & 2.78  & 11.0  \\
    RDMA-Store           & 0.097 & 0.074 & 0.118 & 0.097 & 0.084 & 0.070 \\
    \textbf{\name-Dense} & 0.093 & 0.054 & 0.066 & 0.093 & 0.055 & 0.067 \\
    \midrule
    AReaL-DTE      & 1.23  & 3.82  & 9.09 & 1.12  & 3.79  & 9.24 \\
    NeMo-DCR       & 5.09         & 54.4         & 163         & 5.71         & 48.8         & 176         \\
    RDMA-Store+CS  & 0.112        & 0.132        & 0.808       & 0.118        & 0.265        & 0.813       \\
    \textbf{\name} & 0.178 & 0.131        & 0.421       & 0.112 & 0.122 & 0.441       \\
    \bottomrule
  \end{tabular}
\end{table}

\textbf{Bytes moved (Goal~\ref{goal:shard}).}
During weight synchronization \name-Dense moves fewer bytes than veRL, Miles, and RDMA-Store, because each rollout rank directly reads only its own shard: 61, 244, and 582\,GB of FP32 master weights per weight synchronization for 7B, 30B, and 72B.
veRL and Miles move 1.78$\times$ and 1.27$\times$ these bytes, respectively, because their trainers get every full FP32 tensor across hosts before sending to rollout; veRL then broadcasts it to every rollout rank, while Miles sends each rollout rank only its own shard.
RDMA-Store moves 1.03--1.36$\times$ the bytes, because a one-sided RDMA read fetches only one contiguous range: for a strided shard (the same columns of every row), a rollout rank reads the whole tensor over RDMA, but only its shard from the pool with one strided copy (\S\ref{sec:design-placement}).
Against RDMA-Store, the weight sync time therefore follows the bytes, because over a whole weight synchronization the pool, with tensor placement (\S\ref{sec:design-placement}), and the 400\,Gbps network move the weights at the same rate (60--72 vs.\ 57--70\,GB/s).
WeightBridge is the exception: it sends BF16 weights and therefore moves 0.51$\times$ the bytes, but its rollout ranks wait while its trainer workers copy the weights from CPU memory to GPU memory and convert them to BF16, so its weight sync time is within 9\% of \name-Dense's at 400\,Gbps.

\begin{table}[t]
  \centering
  \footnotesize
  \caption{Bytes moved per weight synchronization (GB) for dense weight synchronization. The last column shows the relative bytes moved compared to \name-Dense.}
  \label{tab:eval-bytes}
  \footnotesize
  \begin{tabular}{@{}llrrrr@{}}
    \toprule
    System & Path & 7B & 30B & 72B & $\times$\name-Dense \\
    \midrule
    veRL                 & Network & 108  & 434 & 1,034 & 1.78 \\
    Miles                & Network & 77.6 & 310 & 739   & 1.27 \\
    WeightBridge         & Network & 30.9 & 124 & 295   & 0.51 \\
    RDMA-Store           & Network & 80.2 & 251 & 792   & 1.03--1.36 \\
    \textbf{\name-Dense} & Pool    & 60.9 & 244 & 582   & 1 \\
    \bottomrule
  \end{tabular}
\end{table}

\textbf{Change set detection (Goal~\ref{goal:changed}).}
\name detects the changed elements inside the optimizer step, so detecting them adds nothing to the trainer stall or the weight sync time: comparing each weight's BF16 bit pattern before and after the update in GPU memory (\S\ref{sec:design-sparse}) takes 0.02--0.31\,s of training time.
AReaL-DTE and NeMo-DCR instead detect them during weight synchronization: AReaL-DTE reconstructs the old weights by inverting the AdamW update, and NeMo-DCR compares every element with a copy of the old weights in CPU memory.
Their detection takes 0.98--8.60\,s and 4.37--152\,s, respectively, at 400\,Gbps, which is 75--94\% of their weight sync time and grows with the model size.
Because RDMA-Store+CS uses \name's change set mechanism, which detects the changed elements in the optimizer step, RDMA-Store+CS takes 1.0--1.24$\times$ \name's weight sync time at 400\,Gbps, whereas AReaL-DTE and NeMo-DCR take 4.5--109$\times$.

\subsection{Ablation of the Training Optimizations}
\label{sec:eval-train}

\begin{figure}[t]
  \centering
  \includegraphics[width=\linewidth]{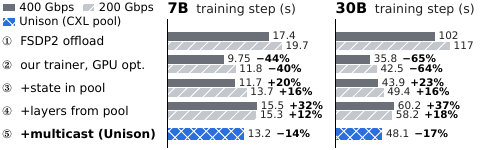}
  \caption{Training step of the trainer alone as each technique of \S\ref{sec:design-training} is added. A percentage is the change against the configuration above. Lower is better.}
  \label{fig:eval-train}
\end{figure}

We run the trainer alone on 7B and 30B and add the techniques (Figure~\ref{fig:eval-train}) of \S\ref{sec:design-training} one at a time; a \emph{training step} is the forward and backward passes and one optimizer step.
Our trainer with the GPU-side optimizer~\circled{2} shortens the training step of unmodified FSDP2 with CPU offload~\circled{1} by 40--65\%, because it accumulates the gradients on the GPU instead of adding them on the CPU after every micro-batch.
Moving the trainer state into the CXL pool~\circled{3} lengthens the training step by 16--23\%, because the optimizer step accesses the trainer state, and the backward pass accumulates the gradients, in the pool, whose bandwidth is lower than that of CPU memory.
Moving the all-gathers of the layers and the reduce-scatters of the gradients from the network to the pool~\circled{4} lengthens the training step by another 12--37\%, because of read amplification (\S\ref{sec:design-training}).
Multicast (\circled{5}, \name) shortens the training step by 14--17\% by removing this amplification.

\subsection{Elastic Scaling}
\label{sec:eval-elastic}

\begin{figure}[t]
  \centering
  \includegraphics[width=\linewidth]{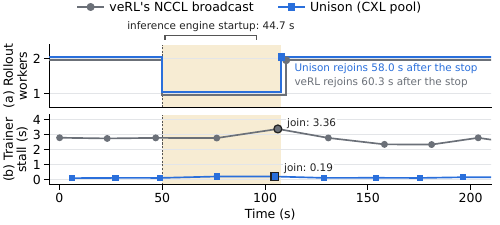}
  \caption{Serving rollout workers (a) and trainer stall per weight synchronization (b) as one of two rollout workers stops at 50\,s (dashed line) and rejoins.}
  \label{fig:eval-elastic}
\end{figure}

We stop and restart one of the two rollout workers of a 7B run with dense weight synchronization, and run veRL's NCCL broadcast.
At the weight synchronization in which the restarted worker rejoins (the \emph{join}), \name's added trainer stall is 6.2$\times$ shorter than the broadcast's (0.096 vs.\ 0.594\,s).
With \name, the restarted worker reads its shards from the pool without involving the trainer, so the trainer stall rises only from 0.10 to 0.19\,s at the join (Figure~\ref{fig:eval-elastic}(b)).
With the broadcast, the trainer must add the restarted worker to the NCCL group, so its stall rises from 2.76 to 3.36\,s.
The join also has a shorter weight sync time (3.25 vs.\ 4.06\,s), and the worker serves again 58.0 vs.\ 60.3\,s after the stop (Figure~\ref{fig:eval-elastic}(a)), 44.7\,s of which is the inference engine startup.

\subsection{Pool Memory vs.\ CPU Memory}
\label{sec:eval-memory}

The pool holds what the baselines keep in CPU memory, the trainer state and the copies of the weights: \name uses 152--1,353\,GB of pool, whereas WeightBridge and RDMA-Store use 139--661\,GB and 172--1,223\,GB of CPU memory beyond what every system uses.
Per parameter, the pool holds 18.6--19.9 bytes (1.35\,TB of the pool's 5.5\,TB for 72B): 4 for the FP32 master weight, 2 for the BF16 weight, 12 for the two Adam moments and the gradient accumulator, and the rest for the change set and the exchange buffers for multicast (\S\ref{sec:design-training}).

\subsection{Training Quality}
\label{sec:eval-quality}

\begin{figure}[t]
  \centering
  \includegraphics[width=\linewidth]{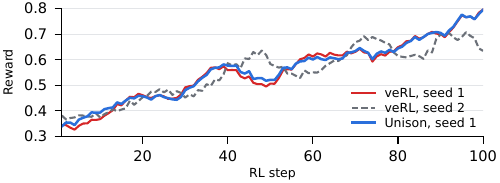}
  \caption{Reward of the 7B model over 100 RL steps, as the mean of a window of 10 RL steps.}
  \label{fig:eval-reward}
\end{figure}

\name, with sparse weight synchronization enabled, reaches the same reward as veRL for the 7B model (Figure~\ref{fig:eval-reward}): over 100 RL steps, the mean reward is 0.562 with \name and 0.559 with veRL.
Both systems use the same random seed, which gives them the same prompts in the same order.
Per RL step, the reward difference between the two systems has a standard deviation of 0.033, against 0.157 between two runs of veRL with different seeds.
The change set and the in-place update therefore do not change what the model learns.

\subsection{Cost Effectiveness}
\label{sec:eval-cost}

\begin{table}[t]
  \centering
  \footnotesize
  \caption{Estimated interconnect costs for four hosts. Each estimate includes a switch and four host adapters. Amortized costs include charge for the fraction of switch ports used (4 of 32 for RDMA and 8 of 32 for CXL, including four memory-side ports) rather than entire switch pricing. CXL pool enclosures and DRAM are excluded.}
  \label{tab:eval-cost}
  \footnotesize
  \begin{tabular}{@{}lrr@{}}
    \toprule
    & Total Cost & Switch Costs Amortized \\
    \midrule
    400\,Gbps RDMA & \$41,875 & \$11,342 \\
    200\,Gbps RDMA & \$19,592 & \$5,701 \\
    CXL &
      \begin{tabular}[t]{@{}r@{}}
        \$6,640
      \end{tabular} &
      \begin{tabular}[t]{@{}r@{}}
        \$2,290
      \end{tabular} \\
    \bottomrule
  \end{tabular}
\end{table}
Table~\ref{tab:eval-cost} estimates the costs of the RDMA and CXL hardware for the setups in our evaluations.~\cite{colfaxsn4700,colfaxconnectx7,routerswitchsn3700,routerswitchconnectx6,beluga,cxlengram}. CXL interconnects are up to $6\times$ cheaper than RDMA while providing comparable RL performance. The spending of memory devices is not included, yet purchasing shared memory can reduce the budget for purchasing host DRAM.

\section{Related Work}
\label{sec:related}

RL post-training systems~\cite{areal,rollart,laminar,streamrl} disaggregate training and rollout to improve concurrency and to enable asynchronous RL.
People further optimize training via memory hierarchy and data offloading~\cite{superoffload,megatrain}. Recent studies~\cite{nemodcr,pulse,arealdte,sparserlsync} also observe that only a small fraction of weights change between consecutive RL steps, reducing synchronization data movement without changing accuracy.
Together, these training practices define the weight synchronization efficiency problem that \name is designed to solve.

\textbf{Weight synchronization.}
Collective-based approaches~\cite{openrlhf,hybridflow,slime} gather and broadcast model weights.
Recent implementations~\cite{milesp2p,weightbridge,ncclm2n,fabriclib,shardfly} optimize weight transfer through layout-aware collectives, selective point-to-point communication, and in-flight tensor conversion, reducing redundant transfers and accommodating parallelism mismatch between training and rollout.
These approaches, however, require pre-defined communication groups or transfer plans, making them inelastic.
Store-based approaches~\cite{rollart,tensorhub} provide a model fetching endpoint via either trainers or an external store, facilitating elastic rollout scaling.
Yet, sending offloaded weights introduces additional data movement.
\name instead unifies the offloading and weight update functionalities in a shared memory pool that's byte-addressable to both training and rollout workers, requiring no explicit transfer planning or additional weight publication.

\textbf{Memory offloading.}
Memory offloading is widely used to overcome the limited capacity of GPU memory, in both scientific computing~\cite{mlr} and deep learning.
For LLM and DNN training, prior work offloads the model state and tensors to CPU memory or heterogeneous memory~\cite{zerooffload,zeroinfinity,zenflow,dynnoffload,sentinel,oversubdl}, and other work plans the parallelism of large-model training on heterogeneous GPU clusters~\cite{heddle}.
For the inference of LLMs and diffusion transformers, prior work offloads the tensors and KV cache from GPU memory to host memory~\cite{lmoffload,llmpilot,bloombee,penelope,chunkflow,autouvm}.
These systems keep the offloaded state private to one host and one engine, whereas \name offloads the training state to a shared pool that also serves the rollout workers.

\textbf{Evaluation of CXL memory.}
Recent studies characterize real CXL memory devices and topologies~\cite{cxlchar,cxltopology} and emulate CXL~3.0 features such as multi-host memory sharing~\cite{ocean}, providing insights into this emerging memory technology.
Building on these insights, we design and evaluate \name on a real CXL memory pool that four hosts share through a CXL switch.

\textbf{Applications of CXL memory.}
CXL memory has been explored by various application domains.
For communication, cMPI~\cite{cmpi} and CXL-CCL~\cite{cxlccl} use CXL shared memory for inter-node MPI and GPU collective communication, respectively, and HydraRPC~\cite{hydrarpc} builds RPC on CXL memory.
CXL memory also supports distributed databases~\cite{tigon,polarcxlmem}, data processing frameworks~\cite{duhu}, shared logs~\cite{borges}, and PCIe device pooling~\cite{oasis}.
For model training, prior studies~\cite{teco,cxlpooloffload,cxlfinetuning} leverage CXL memory for tensor offloading.
For LLM serving, Beluga~\cite{beluga} and TraCT~\cite{tract} share KV cache using CXL memory, while Cairn~\cite{cairn} shares model weights and engine states to accelerate inference cold starts.
CXL memory also expands the memory capacity for LLM inference~\cite{hybridgen,lia,cxlengram}.
\name extends this line of work by exploiting the duality of shared memory as a storage tier and a sharing tier, serving FSDP weight gathering, weight offloading, and rollout weight update in an unified shared weight copy.

\textbf{Tiered memory systems.}
Apart from serving as a shared memory pool, CXL can also be used to build a tiered memory system.
A range of solutions~\cite{mtm,flexmem,tierbpf,ptmt,unimem,tasknvm,merchandiser,nvmplacement,nvmscientific,umap,nvmhpc,warpxpm,ngsoptane,sparta,athena,hmann,recmg,gpuhybridmem,gpuhmmodel,forest,drgpum,mdhm,attmemo} have been proposed to leverage tiered and heterogeneous memory systems to improve application performance.
Unlike these systems, which manage a slow tier that is private to one host, \name manages a tier that the hosts of the trainer and the rollout workers share.

\section{Conclusion}
\label{sec:conclusion}

Existing RL post-training systems transfer the weights because they treat weights as private to the trainer host.
We present \name, a unified weight pool that serves as both the trainer's offload tier and the weight sharing tier.
\name removes the fundamental costs of weight transfer.
\name synchronizes weights up to 109$\times$ faster than SOTA transfer systems, nearly removes the trainer stall, supports elastic scaling, and keeps the training quality.

\bibliographystyle{plain}
\bibliography{bib/sherry,bib/li,bib/group}

@inproceedings{ocean,
  author       = {Yang, Yiwei and Al Rafi, Mujahid and Firoz, Jesun Sahariar and Peng, Zhen and Wang, Xi and Bouasker, Kenza and Ghosh, Sayan and Li, Jie and Wong, Daniel and Li, Dong and Jeon, Hyeran and Barker, Kevin and Tallent, Nathan and Guo, Luanzheng},
  title        = {{OCEAN}: Open-Source {CXL} Emulation for Hyperscale Architecture and Networking},
  booktitle    = {Proceedings of the International Conference for High Performance Computing, Networking, Storage and Analysis (SC)},
  year         = {2026},
  publisher    = {IEEE},
  doi          = {10.1109/SC51908.2026.00136},
}

@inproceedings{cxlchar,
  author       = {Wang, Xi and Liu, Jie and Wu, Jianbo and Yang, Shuangyan and Ren, Jie and Shankar, Bhanu and Li, Dong},
  title        = {Performance Characterization of {CXL} Memory and Its Use Cases},
  booktitle    = {Proceedings of the IEEE International Parallel and Distributed Processing Symposium (IPDPS)},
  year         = {2025},
  publisher    = {IEEE},
  doi          = {10.1109/IPDPS64566.2025.00097},
}

@inproceedings{mlr,
  author       = {Ma, Bin and Nikitin, Viktor and Wang, Xi and Bicer, Tekin and Li, Dong},
  title        = {{mLR}: Scalable Laminography Reconstruction based on Memoization},
  booktitle    = {Proceedings of the International Conference for High Performance Computing, Networking, Storage and Analysis (SC)},
  year         = {2025},
  publisher    = {ACM},
  doi          = {10.1145/3712285.3759805},
}

@article{hybridgen,
  author       = {Lin, Mao and Wang, Xi and Cox, Guilherme and Li, Dong and Jeon, Hyeran},
  title        = {{HybridGen}: Efficient {LLM} Generative Inference via {CPU}-{GPU} Hybrid Computing},
  journal      = {arXiv preprint arXiv:2604.18529},
  year         = {2026},
  url          = {https://arxiv.org/abs/2604.18529},
}

@article{tierbpf,
  author       = {Wang, Xi and Zussman, Tal and Ma, Bin and Cidon, Asaf and Li, Dong},
  title        = {{TierBPF}: Page Migration Admission Control for Tiered Memory via {eBPF}},
  journal      = {arXiv preprint arXiv:2604.12300},
  year         = {2026},
  url          = {https://arxiv.org/abs/2604.12300},
}

@article{ptmt,
  author       = {Wang, Xi and Liu, Jie and Yang, Shuangyan and Kim, Jongryool and Su, Pengfei and Li, Dong},
  title        = {Hybrid Adaptive Tuning for Tiered Memory Systems},
  journal      = {arXiv preprint arXiv:2604.12165},
  year         = {2026},
  url          = {https://arxiv.org/abs/2604.12165},
}

@inproceedings{cxltopology,
  author       = {Wu, Jianbo and Liu, Jie and Kestor, Gokcen and Gioiosa, Roberto and Li, Dong and Marquez, Andres},
  title        = {Performance Study of {CXL} Memory Topology},
  booktitle    = {Proceedings of the International Symposium on Memory Systems (MEMSYS)},
  year         = {2024},
  doi          = {10.1145/3695794.3695809},
}

@inproceedings{recmg,
  author       = {Ren, Jie and Ma, Bin and Yang, Shuangyan and Francis, Benjamin and Ardestani, Ehsan K. and Si, Min and Li, Dong},
  title        = {Machine Learning-Guided Memory Optimization for {DLRM} Inference on Tiered Memory},
  booktitle    = {Proceedings of the 2025 IEEE International Symposium on High Performance Computer Architecture (HPCA)},
  year         = {2025},
  doi          = {10.1109/HPCA61900.2025.00121},
}

@inproceedings{flexmem,
  author       = {Xu, Dong and Ryu, Junhee and Baek, Jinho and Shin, Kwangsik and Su, Pengfei and Li, Dong},
  title        = {{FlexMem}: Adaptive Page Profiling and Migration for Tiered Memory},
  booktitle    = {Proceedings of the 2024 USENIX Annual Technical Conference (USENIX ATC)},
  year         = {2024},
  url          = {https://www.usenix.org/conference/atc24/presentation/xu-dong},
}

@inproceedings{mtm,
  author       = {Ren, Jie and Xu, Dong and Ryu, Junhee and Shin, Kwangsik and Kim, Daewoo and Li, Dong},
  title        = {{MTM}: Rethinking Memory Profiling and Migration for Multi-Tiered Large Memory},
  booktitle    = {Proceedings of the Nineteenth European Conference on Computer Systems (EuroSys)},
  year         = {2024},
  doi          = {10.1145/3627703.3650075},
}

@inproceedings{merchandiser,
  author       = {Xie, Zhen and Liu, Jie and Li, Jiajia and Li, Dong},
  title        = {{Merchandiser}: Data Placement on Heterogeneous Memory for Task-Parallel {HPC} Applications with Load-Balance Awareness},
  booktitle    = {Proceedings of the 28th ACM SIGPLAN Annual Symposium on Principles and Practice of Parallel Programming (PPoPP)},
  year         = {2023},
  doi          = {10.1145/3572848.3577497},
}

@inproceedings{sentinel,
  author       = {Ren, Jie and Luo, Jiaolin and Wu, Kai and Zhang, Minjia and Jeon, Hyeran and Li, Dong},
  title        = {{Sentinel}: Efficient Tensor Migration and Allocation on Heterogeneous Memory Systems for Deep Learning},
  booktitle    = {Proceedings of the 2021 IEEE International Symposium on High-Performance Computer Architecture (HPCA)},
  year         = {2021},
  doi          = {10.1109/HPCA51647.2021.00057},
}

@inproceedings{warpxpm,
  author       = {Ren, Jie and Luo, Jiaolin and Peng, Ivy and Wu, Kai and Li, Dong},
  title        = {Optimizing Large-Scale Plasma Simulations on Persistent Memory-based Heterogeneous Memory with Effective Data Placement Across Memory Hierarchy},
  booktitle    = {Proceedings of the 35th ACM International Conference on Supercomputing (ICS)},
  year         = {2021},
  doi          = {10.1145/3447818.3460356},
}

@inproceedings{athena,
  author       = {Liu, Jiawen and Li, Dong and Gioiosa, Roberto and Li, Jiajia},
  title        = {{Athena}: High-Performance Sparse Tensor Contraction Sequence on Heterogeneous Memory},
  booktitle    = {Proceedings of the 35th ACM International Conference on Supercomputing (ICS)},
  year         = {2021},
  doi          = {10.1145/3447818.3460355},
}

@inproceedings{mdhm,
  author       = {Xie, Zhen and Dong, Wenqian and Liu, Jie and Peng, Ivy and Ma, Yanbao and Li, Dong},
  title        = {{MD-HM}: Memoization-based Molecular Dynamics Simulations on Big Memory System},
  booktitle    = {Proceedings of the 35th ACM International Conference on Supercomputing (ICS)},
  year         = {2021},
  doi          = {10.1145/3447818.3460365},
}

@inproceedings{sparta,
  author       = {Liu, Jiawen and Ren, Jie and Gioiosa, Roberto and Li, Dong and Li, Jiajia},
  title        = {{Sparta}: High-Performance, Element-Wise Sparse Tensor Contraction on Heterogeneous Memory},
  booktitle    = {Proceedings of the 26th ACM SIGPLAN Symposium on Principles and Practice of Parallel Programming (PPoPP)},
  year         = {2021},
  doi          = {10.1145/3437801.3441581},
}

@inproceedings{hmann,
  author       = {Ren, Jie and Zhang, Minjia and Li, Dong},
  title        = {{HM-ANN}: Efficient Billion-Point Nearest Neighbor Search on Heterogeneous Memory},
  booktitle    = {Advances in Neural Information Processing Systems (NeurIPS)},
  volume       = {33},
  year         = {2020},
}

@misc{ngsoptane,
  author       = {Luo, Jiaolin and Guo, Luanzheng and Ren, Jie and Wu, Kai and Li, Dong},
  title        = {Enabling Faster {NGS} Analysis on {Optane}-based Heterogeneous Memory},
  howpublished = {Research poster at the International Conference for High Performance Computing, Networking, Storage and Analysis (SC20), \url{https://sc20.supercomputing.org/proceedings/tech_poster/tech_poster_pages/rpost119.html}},
  year         = {2020},
}

@inproceedings{nvmhpc,
  author       = {Peng, Ivy and Wu, Kai and Ren, Jie and Li, Dong and Gokhale, Maya},
  title        = {Demystifying the Performance of {HPC} Scientific Applications on {NVM}-based Memory Systems},
  booktitle    = {Proceedings of the 2020 IEEE International Parallel and Distributed Processing Symposium (IPDPS)},
  year         = {2020},
  doi          = {10.1109/IPDPS47924.2020.00098},
}

@inproceedings{umap,
  author       = {Peng, Ivy and McFadden, Marty and Green, Eric and Iwabuchi, Keita and Wu, Kai and Li, Dong and Pearce, Roger and Gokhale, Maya},
  title        = {{UMap}: Enabling Application-driven Optimizations for Page Management},
  booktitle    = {Proceedings of the 2019 IEEE/ACM Workshop on Memory Centric High Performance Computing (MCHPC)},
  year         = {2019},
  doi          = {10.1109/MCHPC49590.2019.00017},
}

@inproceedings{tasknvm,
  author       = {Wu, Kai and Ren, Jie and Li, Dong},
  title        = {Runtime Data Management on Non-Volatile Memory-based Heterogeneous Memory for Task-Parallel Programs},
  booktitle    = {Proceedings of the International Conference for High Performance Computing, Networking, Storage and Analysis (SC)},
  year         = {2018},
  doi          = {10.1109/SC.2018.00034},
}

@inproceedings{unimem,
  author       = {Wu, Kai and Huang, Yingchao and Li, Dong},
  title        = {{Unimem}: Runtime Data Management on Non-Volatile Memory-based Heterogeneous Main Memory},
  booktitle    = {Proceedings of the International Conference for High Performance Computing, Networking, Storage and Analysis (SC)},
  year         = {2017},
  doi          = {10.1145/3126908.3126923},
}

@inproceedings{gpuhmmodel,
  author       = {Huang, Yingchao and Li, Dong},
  title        = {Performance Modeling for Optimal Data Placement on {GPU} with Heterogeneous Memory Systems},
  booktitle    = {Proceedings of the 2017 IEEE International Conference on Cluster Computing (CLUSTER)},
  year         = {2017},
  doi          = {10.1109/CLUSTER.2017.42},
}

@inproceedings{nvmplacement,
  author       = {Wu, Panruo and Li, Dong and Chen, Zizhong and Vetter, Jeffrey S. and Mittal, Sparsh},
  title        = {Algorithm-Directed Data Placement in Explicitly Managed Non-Volatile Memory},
  booktitle    = {Proceedings of the 25th ACM International Symposium on High-Performance Parallel and Distributed Computing (HPDC)},
  year         = {2016},
  doi          = {10.1145/2907294.2907321},
}

@inproceedings{gpuhybridmem,
  author       = {Wang, Bin and Wu, Bo and Li, Dong and Shen, Xipeng and Yu, Weikuan and Jiao, Yizheng and Vetter, Jeffrey S.},
  title        = {Exploring Hybrid Memory for {GPU} Energy Efficiency through Software-Hardware Co-Design},
  booktitle    = {Proceedings of the 22nd International Conference on Parallel Architectures and Compilation Techniques (PACT)},
  year         = {2013},
  doi          = {10.1109/PACT.2013.6618807},
}

@inproceedings{nvmscientific,
  author       = {Li, Dong and Vetter, Jeffrey S. and Marin, Gabriel and McCurdy, Collin and Cira, Cristian and Liu, Zhuo and Yu, Weikuan},
  title        = {Identifying Opportunities for Byte-Addressable Non-Volatile Memory in Extreme-Scale Scientific Applications},
  booktitle    = {Proceedings of the 26th IEEE International Parallel and Distributed Processing Symposium (IPDPS)},
  year         = {2012},
  doi          = {10.1109/IPDPS.2012.89},
}

@article{attmemo,
  author       = {Feng, Yuan and Jeon, Hyeran and Blagojevic, Filip and Guyot, Cyril and Li, Qing and Li, Dong},
  title        = {{AttMEMO}: Accelerating Transformers with Memoization on Big Memory Systems},
  journal      = {arXiv preprint arXiv:2301.09262},
  year         = {2023},
}

@article{zenflow,
  author       = {Lan, Tingfeng and Wu, Yusen and Ma, Bin and Su, Zhaoyuan and Yang, Rui and Bicer, Tekin and Tanaka, Masahiro and Ruwase, Olatunji and Li, Dong and Cheng, Yue},
  title        = {{ZenFlow}: Enabling Stall-Free Offloading for {LLM} Training},
  journal      = {Proceedings of the ACM on Management of Data (SIGMOD)},
  volume       = {4},
  number       = {4},
  pages        = {1--28},
  year         = {2026},
  doi          = {10.1145/3837130},
}

@article{heddle,
  author       = {Kim, Taeyoon and Song, Yonguk and Choy, Seoyeong and Duan, Hexiao and Li, Dong and Park, Seo Jin and Jeon, Myeongjae},
  title        = {{Heddle}: Learning Structural Templates for Parallelism Planning on Heterogeneous {GPU} Clusters},
  journal      = {arXiv preprint arXiv:2609.34244},
  year         = {2026},
}

@inproceedings{dynnoffload,
  author       = {Ren, Jie and Xu, Dong and Yang, Shuangyan and Zhao, Jiacheng and Li, Zhicheng and Navasca, Christian and Wang, Chenxi and Xu, Harry and Li, Dong},
  title        = {Enabling Large Dynamic Neural Network Training with Learning-based Memory Management},
  booktitle    = {Proceedings of the 2024 IEEE International Symposium on High-Performance Computer Architecture (HPCA)},
  year         = {2024},
  doi          = {10.1109/HPCA57654.2024.00066},
}

@inproceedings{llmpilot,
  author       = {Kim, Jinwoo and Kim, Kihyun and Chung, Hyunsun and Yang, Jihoon and Kim, James J. and Li, Dong and Kim, Youngjae},
  title        = {{LLM-Pilot}: {SLO}-Aware and Cost-Efficient {LLM} Serving on Public Cloud {VM} Clusters via Offloading},
  booktitle    = {Proceedings of the 26th IEEE International Symposium on Cluster, Cloud and Internet Computing (CCGrid)},
  year         = {2026},
  doi          = {10.1109/CCGrid68966.2026.00023},
}

@inproceedings{lmoffload,
  author       = {Wu, Jianbo and Ren, Jie and Yang, Shuangyan and Parasyris, Konstantinos and Georgakoudis, Giorgis and Laguna, Ignacio and Li, Dong},
  title        = {{LM-Offload}: Performance Model-Guided Generative Inference of Large Language Models with Parallelism Control},
  booktitle    = {Proceedings of the 2025 IEEE International Parallel and Distributed Processing Symposium Workshops (IPDPSW)},
  year         = {2025},
  doi          = {10.1109/IPDPSW66978.2025.00134},
}

@article{bloombee,
  author       = {Chen, Jiu and Yang, Shuangyan and Xiong, Xu and Duan, Hexiao and Zhang, Xinran and Ren, Jie and Li, Dong},
  title        = {Distributed Generative Inference of {LLM} at Internet Scales with Multi-Dimensional Communication Optimization},
  journal      = {arXiv preprint arXiv:2604.21072},
  year         = {2026},
}

@article{penelope,
  author       = {Fan, Jiakun and Meng, Han and Xia, Yuxuan and Chen, Hao Mark and Li, Dong and Nikolopoulos, Dimitrios S.},
  title        = {Rethinking {KV} Cache Eviction for Agentic {LLM} Serving},
  journal      = {arXiv preprint arXiv:2611.00391},
  year         = {2026},
}

@article{chunkflow,
  author       = {Meng, Han and Liu, Danny Willow and Li, Dong},
  title        = {{ChunkFlow}: Communication-Aware Chunked Prefetching for Layerwise Offloading in Distributed Diffusion Transformer Inference},
  journal      = {arXiv preprint arXiv:2605.11335},
  year         = {2026},
}

@inproceedings{oversubdl,
  author       = {Lin, Mao and Jeon, Hyeran},
  title        = {Understanding Oversubscribed Memory Management for Deep Learning Training},
  booktitle    = {Proceedings of the 5th Workshop on Machine Learning and Systems (EuroMLSys)},
  year         = {2025},
  doi          = {10.1145/3721146.3721955},
}

@article{autouvm,
  author       = {Lin, Mao and Feng, Hui and Ding, Xianzhong and Cox, Guilherme and Wang, Qian and Jeon, Hyeran},
  title        = {{AutoUVM}: Automated Prefetching Framework for {LLMs} under {UVM} Oversubscription},
  journal      = {arXiv preprint arXiv:2609.06172},
  year         = {2026},
  url          = {https://arxiv.org/abs/2609.06172},
}

@inproceedings{forest,
  author       = {Lin, Mao and Feng, Yuan and Cox, Guilherme and Jeon, Hyeran},
  title        = {{Forest}: Access-aware {GPU} {UVM} Management},
  booktitle    = {Proceedings of the 52nd Annual International Symposium on Computer Architecture (ISCA)},
  year         = {2025},
  doi          = {10.1145/3695053.3731047},
}

@inproceedings{drgpum,
  author       = {Lin, Mao and Zhou, Keren and Su, Pengfei},
  title        = {{DrGPUM}: Guiding Memory Optimization for {GPU}-Accelerated Applications},
  booktitle    = {Proceedings of the 28th ACM International Conference on Architectural Support for Programming Languages and Operating Systems (ASPLOS)},
  year         = {2023},
  doi          = {10.1145/3582016.3582044},
}

@inproceedings{megatrain,
  author       = {Yuan, Zhengqing and Sun, Hanchi and Sun, Lichao and Ye, Yanfang (Fanny)},
  title        = {{MegaTrain}: Full Precision Training of {100B+} Parameter Large Language Models on a Single {GPU}},
  booktitle    = {Proceedings of the 3rd Conference on Language Modeling (COLM)},
  year         = {2026},
  url          = {https://proceedings.colm.cc/paper_files/paper/2026/hash/4f0396df41b7ddcd10cafe7c16e0db85-Abstract-Conference.html},
}

@article{sparserlsync,
  author       = {Hu, Lucas and Zhao, Ranchi and Zhu, Isaac and Zhang, Zach and Zhang, Hscos and Yin, Hugh and Zhao, Jason},
  title        = {{SparseRL-Sync}: Lossless Weight Synchronization with {\textasciitilde{}100x} Less Communication},
  journal      = {arXiv preprint arXiv:2605.07330},
  year         = {2026},
  url          = {https://arxiv.org/abs/2605.07330},
}

@article{shardfly,
  author       = {Xiao, Jiayu and Wang, Ye and Zhang, Zhi and Guo, Jiarui and Liu, Kan and Lan, Tao and Yu, Minchen},
  title        = {When Shards Fly: Cross-Tensor In-Flight Conversion for Low-Latency, Low-Memory Weight Updates in Disaggregated {RL}},
  journal      = {arXiv preprint arXiv:2611.00646},
  year         = {2026},
  url          = {https://arxiv.org/abs/2611.00646},
}

@article{cxlpooloffload,
  author       = {Ma, Yue and Xu, Dongwei and He, Peng and Fu, Hao and Jing, Ying and Zhang, Sheng and Liu, Fangming and Wang, Bowen and Wan, Haiyuan and Yue, Zhirun},
  title        = {Efficient Tensor Offloading Based on {CXL} Memory Pool for Extreme Scale Deep Learning},
  journal      = {IEEE Transactions on Computers},
  volume       = {75},
  number       = {4},
  pages        = {1335--1348},
  year         = {2026},
  doi          = {10.1109/TC.2026.3657493},
}

@article{cxlfinetuning,
  author       = {Liaw, Yong-Cheng and Chen, Shuo-Han},
  title        = {Analysis and Optimized {CXL}-Attached Memory Allocation for Long-Context {LLM} Fine-Tuning},
  journal      = {arXiv preprint arXiv:2507.03305},
  year         = {2025},
  note         = {Accepted to IEEE Transactions on Emerging Topics in Computing},
  url          = {https://arxiv.org/abs/2507.03305},
}

@article{cairn,
  author       = {Kim, Hongjin and Kim, Igjae and Choi, Kwanghoon and Ha, Minho and Huh, Jaehyuk},
  title        = {Fast Serverless {LLM} Cold Starts by Sharing and Prewarming Startup Work},
  journal      = {arXiv preprint arXiv:2611.16180},
  year         = {2026},
  url          = {https://arxiv.org/abs/2611.16180},
}

@misc{colfaxsn4700,
  author       = {{Colfax Direct}},
  title        = {{Mellanox Spectrum-3 SN4700} 32-Port {400GbE} Open {Ethernet} Switch with {Cumulus Linux} ({MSN4700-WS2RC})},
  howpublished = {\url{https://colfaxdirect.com/store/pc/viewPrd.asp?idproduct=4136}},
  note         = {Accessed 2026-12},
}

@misc{colfaxconnectx7,
  author       = {{Colfax Direct}},
  title        = {{NVIDIA ConnectX-7} Single-Port {400GbE} Adapter ({MCX75310AAS-NEAT})},
  howpublished = {\url{https://colfaxdirect.com/store/pc/viewPrd.asp?idproduct=4107}},
  note         = {Accessed 2026-12},
}

@misc{routerswitchsn3700,
  author       = {{Router-Switch.com}},
  title        = {{NVIDIA Mellanox Spectrum-2 SN3700} 32-Port {200GbE} Switch ({MSN3700-VS2FO})},
  howpublished = {\href{https://www.router-switch.com/msn3700-vs2fo.html}{Vendor listing} and \href{https://networking-docs.nvidia.com/sn3000hw/ordering-information}{NVIDIA ordering information}},
  note         = {Accessed 2026-12},
}

@misc{routerswitchconnectx6,
  author       = {{Router-Switch.com}},
  title        = {{NVIDIA ConnectX-6} Single-Port {200GbE} Adapter ({MCX653105A-HDAT})},
  howpublished = {\href{https://www.router-switch.com/mcx653105a-hdat.html}{Vendor listing} and \href{https://docs.nvidia.com/networking/display/nvidia-connectx-6-infiniband-ethernet-adapter-cards-user-manual.pdf#page=3}{NVIDIA ordering information}},
  note         = {Accessed 2026-12},
}

@inproceedings{cxlengram,
  author       = {Ma, Ruiyang and Ma, Teng and Su, Zhiyuan and Zha, Hantian and Zhao, Xinpeng and Shang, Xuchun and Yi, Xingrui and Liu, Zheng and Cao, Zhu and Wu, An and Dou, Zhichong and Liu, Ziqian and Kuang, Daikang and Luo, Guojie},
  title        = {Pooling {Engram} Conditional Memory in Large Language Models using {CXL}},
  booktitle    = {Proceedings of the Sixth European Workshop on Machine Learning and Systems (EuroMLSys)},
  year         = {2026},
  pages        = {225--231},
  doi          = {10.1145/3805621.3807654},
  note         = {\href{https://arxiv.org/abs/2603.10087}{Open-access preprint}},
}

@article{grpo,
  author       = {Shao, Zhihong and Wang, Peiyi and Zhu, Qihao and Xu, Runxin and Song, Junxiao and Bi, Xiao and Zhang, Haowei and Zhang, Mingchuan and Li, Y. K. and Wu, Y. and Guo, Daya},
  title        = {{DeepSeekMath}: Pushing the Limits of Mathematical Reasoning in Open Language Models},
  journal      = {arXiv preprint arXiv:2402.03300},
  year         = {2024},
}

@article{deepseekr1,
  title={{DeepSeek-R1}: Incentivizing Reasoning Capability in {LLMs} via Reinforcement Learning},
  author={Guo, Daya and Yang, Dejian and Zhang, Haowei and Song, Junxiao and Wang, Peiyi and Zhu, Qihao and Xu, Runxin and Zhang, Ruoyu and Ma, Shirong and Bi, Xiao and others},
  journal={arXiv preprint arXiv:2501.12948},
  year={2025}
}

@inproceedings{hybridflow,
  author       = {Sheng, Guangming and Zhang, Chi and Ye, Zilingfeng and Wu, Xibin and Zhang, Wang and Zhang, Ru and Peng, Yanghua and Lin, Haibin and Wu, Chuan},
  title        = {{HybridFlow}: A Flexible and Efficient {RLHF} Framework},
  booktitle    = {Proceedings of the Twentieth European Conference on Computer Systems (EuroSys)},
  pages        = {1279--1297},
  year         = {2025},
  doi          = {10.1145/3689031.3696075},
}

@inproceedings{openrlhf,
  author       = {Hu, Jian and Wu, Xibin and Shen, Wei and Liu, Jason Klein and Wang, Weixun and Jiang, Songlin and Wang, Haoran and Chen, Hao and Chen, Bin and Fang, Wenkai and {Xianyu} and Cao, Yu and Xu, Haotian and Liu, Yiming},
  title        = {{OpenRLHF}: A {Ray}-based Easy-to-use, Scalable and High-performance {RLHF} Framework},
  booktitle    = {Proceedings of the 2025 Conference on Empirical Methods in Natural Language Processing: System Demonstrations (EMNLP)},
  pages        = {656--666},
  year         = {2025},
  doi          = {10.18653/v1/2025.emnlp-demos.48},
}

@misc{slime,
  author       = {Zhu, Zilin and Xie, Chengxing and Lv, Xin and {slime Contributors}},
  title        = {{slime}: An {LLM} Post-Training Framework for {RL} Scaling},
  howpublished = {\url{https://github.com/THUDM/slime}},
  year         = {2025},
  note         = {GitHub repository. Accessed 2026-11},
}

@article{miles,
  author       = {{RadixArk} and Chen, Tom and Cheng, Mao and Dong, Shi and Du, Kangrui and Jiang, Yanbin and Li, Jiajun and Li, Yiming and Lin, Tao and Su, Yusheng and Ye, Andy and Yuan, Yueming and Zeng, Zhichen},
  title        = {{Miles v0.1}: Production-Level Post-Training},
  journal      = {arXiv preprint arXiv:2609.08368},
  year         = {2026},
}

@misc{milesp2p,
  author       = {Guo, Jiadong and Ji, Xin and Ruan, Letian and Ma, Teng and Zhao, Chenyang and Yuan, Yueming and Zeng, Zhichen},
  title        = {Updating {1T} Parameters in Seconds --- {P2P} Weight Transfer in Large Scale Distributed {RL}},
  howpublished = {\url{https://www.lmsys.org/blog/2026-04-29-p2p-update/}},
  month        = apr,
  year         = {2026},
  note         = {LMSYS Org blog. Accessed 2026-11},
}

@inproceedings{laminar,
  author       = {Sheng, Guangming and Tong, Yuxuan and Wan, Borui and Zhang, Wang and Jia, Chaobo and Wu, Xibin and Wu, Yuqi and Li, Xiang and Zhang, Chi and Peng, Yanghua and Lin, Haibin and Liu, Xin and Wu, Chuan},
  title        = {{Laminar}: A Scalable Asynchronous {RL} Post-Training Framework},
  booktitle    = {Proceedings of the 21st European Conference on Computer Systems (EuroSys)},
  pages        = {400--422},
  year         = {2026},
  doi          = {10.1145/3767295.3803580},
}

@inproceedings{rollart,
  author       = {Gao, Wei and Zhao, Yuheng and Wu, Tianyuan and Xiong, Shaopan and Wang, Weixun and An, Dakai and Cao, Lunxi and Muhtar, Dilxat and Liu, Zichen and Zhao, Haizhou and Huang, Ju and Yang, Siran and Li, Yongbin and Su, Wenbo and Wang, Jiamang and Qu, Lin and Zheng, Bo and Wang, Wei},
  title        = {{RollArt}: Disaggregated Multi-Task Agentic {RL} Training at Scale},
  booktitle    = {Proceedings of the 20th USENIX Symposium on Operating Systems Design and Implementation (OSDI)},
  pages        = {863--881},
  year         = {2026},
  url          = {https://www.usenix.org/conference/osdi26/presentation/gao},
}

@article{streamrl,
  author       = {Zhong, Yinmin and Zhang, Zili and Song, Xiaoniu and Hu, Hanpeng and Jin, Chao and Wu, Bingyang and Chen, Nuo and Chen, Yukun and Zhou, Yu and Wan, Changyi and Zhou, Hongyu and Jiang, Yimin and Zhu, Yibo and Jiang, Daxin},
  title        = {{StreamRL}: Scalable, Heterogeneous, and Elastic {RL} for {LLMs} with Disaggregated Stream Generation},
  journal      = {arXiv preprint arXiv:2504.15930},
  year         = {2025},
}

@inproceedings{areal,
  author       = {Fu, Wei and Gao, Jiaxuan and Shen, Xujie and Zhu, Chen and Mei, Zhiyu and He, Chuyi and Xu, Shusheng and Wei, Guo and Mei, Jun and Wang, Jiashu and Yang, Tongkai and Yuan, Binhang and Wu, Yi},
  title        = {{AReaL}: A Large-Scale Asynchronous Reinforcement Learning System for Language Reasoning},
  booktitle    = {Advances in Neural Information Processing Systems (NeurIPS)},
  volume       = {38},
  year         = {2025},
  doi          = {10.52202/085713-1218},
}

@article{arealhex,
  author       = {Yan, Ran and Jiang, Youhe and Wu, Tianyuan and Gao, Jiaxuan and Mei, Zhiyu and Fu, Wei and Mai, Haohui and Wang, Wei and Wu, Yi and Yuan, Binhang},
  title        = {{AReaL-Hex}: Accommodating Asynchronous {RL} Training over Heterogeneous {GPUs}},
  journal      = {arXiv preprint arXiv:2511.00796},
  year         = {2025},
}

@article{weightbridge,
  author       = {Jiang, Xuanlin and Hsia, Samuel and Kuchnik, Michael and DeVito, Zachary and Yu, Minlan and Wu, Carole-Jean},
  title        = {{WeightBridge}: An Efficient Weight Transfer Library for Reinforcement Learning},
  journal      = {arXiv preprint arXiv:2609.25442},
  year         = {2026},
}

@article{ncclm2n,
  author       = {Kandadi, Kaushik and Kwon, Youngeun and Potluri, Sreeram and Chu, Ching-Hsiang and Wen, Ke and Kousha, Pouya and Lym, Sangkug and Nitin, Nitin and Venkata, Manjunath Gorentla},
  title        = {{NCCL M2N}: A Layout- and Topology-Aware Collective for Distributed Tensor Resharding},
  journal      = {arXiv preprint arXiv:2610.07516},
  year         = {2026},
}

@inproceedings{fabriclib,
  author       = {Licker, Nandor and Hu, Kevin and Zaytsev, Vladimir and Chen, Lequn},
  title        = {{fabric-lib}: {RDMA} Point-to-Point Communication for {LLM} Systems},
  booktitle    = {Proceedings of Machine Learning and Systems (MLSys)},
  volume       = {8},
  pages        = {169--185},
  year         = {2026},
  url          = {https://proceedings.mlsys.org/paper_files/paper/2026/hash/dea9b4b6f55ae611c54065d6fc750755-Abstract-Conference.html},
}

@inproceedings{tensorhub,
  author       = {Ye, Chenhao and Zhang, Huaizheng and Han, Mingcong and Zhong, Baoquan and Li, Xiang and Chen, Qixiang and Zhang, Xinyi and Zhang, Weidong and Jiang, Kaihua and Zhang, Wang and Sun, He and Xiao, Wencong and Arpaci-Dusseau, Andrea C. and Arpaci-Dusseau, Remzi H.},
  title        = {{TensorHub}: Scalable and Elastic Weight Transfer for {LLM} {RL} Training},
  booktitle    = {Proceedings of the ACM SIGOPS 32nd Symposium on Operating Systems Principles (SOSP)},
  pages        = {882--897},
  year         = {2026},
  doi          = {10.1145/3830418.3843859},
}

@article{nemodcr,
  author       = {Jiang, Songlin and Li, Zhiyu and Kong, Terry and Yao, Yu and Kwon, Youngeun and Nguyen, Bernard and Aithal, Ashwath and Di Francesco, Mario},
  title        = {{NeMo-DCR}: Bit-Exact Delta-Compressed Refit for Scalable Agentic {RL} at Trillion-Parameter Scale},
  journal      = {arXiv preprint arXiv:2610.08430},
  year         = {2026},
}

@article{arealdte,
  author       = {Peng, Yingqi and Zhang, Jiawei and Zhou, Wenhao and Xu, Ruida and Yan, Ran and Dong, Wei and Gao, Yi and Ding, Zhiqiang and Yang, Tongkai and Yuan, Binhang},
  title        = {{AReaL-DTE}: Sparse Policy-Weight Transfer for Online Agentic Reinforcement Learning},
  journal      = {arXiv preprint arXiv:2608.00455},
  year         = {2026},
}

@inproceedings{pulse,
  author       = {Miahi, Erfan and Belilovsky, Eugene},
  title        = {Understanding and Exploiting Weight Update Sparsity for Communication-Efficient Distributed {RL}},
  booktitle    = {AXIOM: Foundations of Efficient Deep Learning (Workshop at NeurIPS 2026)},
  year         = {2026},
  note         = {Workshop poster. arXiv:2602.03839},
}

@inproceedings{vllm,
  author       = {Kwon, Woosuk and Li, Zhuohan and Zhuang, Siyuan and Sheng, Ying and Zheng, Lianmin and Yu, Cody Hao and Gonzalez, Joseph E. and Zhang, Hao and Stoica, Ion},
  title        = {Efficient Memory Management for Large Language Model Serving with {PagedAttention}},
  booktitle    = {Proceedings of the 29th Symposium on Operating Systems Principles (SOSP)},
  pages        = {611--626},
  year         = {2023},
  doi          = {10.1145/3600006.3613165},
}

@inproceedings{sglang,
  author       = {Zheng, Lianmin and Yin, Liangsheng and Xie, Zhiqiang and Sun, Chuyue and Huang, Jeff and Yu, Cody Hao and Cao, Shiyi and Kozyrakis, Christos and Stoica, Ion and Gonzalez, Joseph E. and Barrett, Clark and Sheng, Ying},
  title        = {{SGLang}: Efficient Execution of Structured Language Model Programs},
  booktitle    = {Advances in Neural Information Processing Systems (NeurIPS)},
  volume       = {37},
  pages        = {62557--62583},
  year         = {2024},
  doi          = {10.52202/079017-2000},
}

@inproceedings{zero,
  author       = {Rajbhandari, Samyam and Rasley, Jeff and Ruwase, Olatunji and He, Yuxiong},
  title        = {{ZeRO}: Memory Optimizations Toward Training Trillion Parameter Models},
  booktitle    = {Proceedings of the International Conference for High Performance Computing, Networking, Storage and Analysis (SC)},
  pages        = {1--16},
  year         = {2020},
  doi          = {10.1109/sc41405.2020.00024},
}

@inproceedings{zerooffload,
  author       = {Ren, Jie and Rajbhandari, Samyam and Aminabadi, Reza Yazdani and Ruwase, Olatunji and Yang, Shuangyan and Zhang, Minjia and Li, Dong and He, Yuxiong},
  title        = {{ZeRO-Offload}: Democratizing Billion-Scale Model Training},
  booktitle    = {Proceedings of the 2021 USENIX Annual Technical Conference (USENIX ATC)},
  pages        = {551--564},
  year         = {2021},
  url          = {https://www.usenix.org/conference/atc21/presentation/ren-jie},
}

@inproceedings{zeroinfinity,
  author       = {Rajbhandari, Samyam and Ruwase, Olatunji and Rasley, Jeff and Smith, Shaden and He, Yuxiong},
  title        = {{ZeRO-Infinity}: Breaking the {GPU} Memory Wall for Extreme Scale Deep Learning},
  booktitle    = {Proceedings of the International Conference for High Performance Computing, Networking, Storage and Analysis (SC)},
  pages        = {1--14},
  year         = {2021},
  doi          = {10.1145/3458817.3476205},
}

@inproceedings{superoffload,
  author       = {Lian, Xinyu and Tanaka, Masahiro and Ruwase, Olatunji and Zhang, Minjia},
  title        = {{SuperOffload}: Unleashing the Power of Large-Scale {LLM} Training on Superchips},
  booktitle    = {Proceedings of the 31st ACM International Conference on Architectural Support for Programming Languages and Operating Systems (ASPLOS), Volume 1},
  pages        = {249--264},
  year         = {2026},
  doi          = {10.1145/3760250.3762217},
}

@inproceedings{adam,
  author       = {Kingma, Diederik P. and Ba, Jimmy},
  title        = {{Adam}: A Method for Stochastic Optimization},
  booktitle    = {Proceedings of the 3rd International Conference on Learning Representations (ICLR)},
  year         = {2015},
}

@misc{nccl,
  author       = {{NVIDIA}},
  title        = {{NVIDIA Collective Communications Library} ({NCCL})},
  howpublished = {\url{https://developer.nvidia.com/nccl}},
  note         = {Accessed 2026-11},
}

@misc{cudabestpractices,
  author       = {{NVIDIA}},
  title        = {{CUDA C++} Best Practices Guide, Release 13.5},
  howpublished = {\url{https://docs.nvidia.com/cuda/cuda-c-best-practices-guide/index.html}},
  note         = {Section 10.1. Accessed 2026-12},
}

@article{ncclx,
  author       = {Si, Min and Balaji, Pavan and Chen, Yongzhou and Chu, Ching-Hsiang and Gangidi, Adi and Hasan, Saif and Iyengar, Subodh and Johnson, Dan and Liu, Bingzhe and Ren, Regina and Shah, Deep and Shetty, Ashmitha Jeevaraj and Steinbrecher, Greg and Wang, Yulun and Wu, Bruce and Xie, Xinfeng and Yang, Jingyi and Yang, Mingran and Yu, Kenny and Yu, Minlan and Zhao, Cen and Bland, Wes and Boyda, Denis and Gumudavelli, Suman and Kannan, Prashanth and Lumezanu, Cristian and Miao, Rui and Qu, Zhe and Ramesh, Venkat and Samoylov, Maxim and Seidel, Jan and Sundaresan, Srikanth and Tian, Feng and Tan, Qiye and Zhang, Shuqiang and Zhao, Yimeng and Zheng, Shengbao and Zhu, Art and Zeng, Hongyi},
  title        = {Collective Communication for 100k+ {GPUs}},
  journal      = {arXiv preprint arXiv:2510.20171},
  year         = {2025},
}

@article{cxlintro,
  author       = {Das Sharma, Debendra and Blankenship, Robert and Berger, Daniel},
  title        = {An Introduction to the {Compute Express Link} ({CXL}) Interconnect},
  journal      = {ACM Computing Surveys},
  volume       = {56},
  number       = {11},
  pages        = {290:1--290:37},
  year         = {2024},
  doi          = {10.1145/3669900},
}

@inproceedings{pond,
  author       = {Li, Huaicheng and Berger, Daniel S. and Hsu, Lisa and Ernst, Daniel and Zardoshti, Pantea and Novakovic, Stanko and Shah, Monish and Rajadnya, Samir and Lee, Scott and Agarwal, Ishwar and Hill, Mark D. and Fontoura, Marcus and Bianchini, Ricardo},
  title        = {{Pond}: {CXL}-Based Memory Pooling Systems for Cloud Platforms},
  booktitle    = {Proceedings of the 28th ACM International Conference on Architectural Support for Programming Languages and Operating Systems (ASPLOS), Volume 2},
  pages        = {574--587},
  year         = {2023},
  doi          = {10.1145/3575693.3578835},
}

@inproceedings{cxlccl,
  author       = {Xu, Dong and Meng, Han and Chen, Xinyu and Zhu, Dengcheng and Tang, Wei and Liu, Fei and Xie, Liguang and Xiang, Wu and Shi, Rui and Li, Yue and Hu, Henry and Zhang, Hui and Jiang, Jianping and Li, Dong},
  title        = {{CXL-CCL}: Inter-Node Collective {GPU}-Communication Using a {CXL} Shared Memory Pool},
  booktitle    = {Proceedings of the 40th ACM International Conference on Supercomputing (ICS)},
  pages        = {766--779},
  year         = {2026},
  doi          = {10.1145/3797905.3807846},
}

@article{beluga,
  author       = {Yang, Xinjun and Hu, Qingda and Li, Junru and Li, Feifei and Zhu, Yicong and Zhou, Yuqi and Lin, Qiuru and Dai, Jian and Kong, Yang and Zhang, Jiayu and Xu, Guoqiang and Liu, Qiang},
  title        = {{Beluga}: A {CXL}-Based Memory Architecture for Scalable and Efficient {LLM} {KVCache} Management},
  journal      = {Proceedings of the ACM on Management of Data (SIGMOD)},
  volume       = {4},
  number       = {1},
  pages        = {1--29},
  year         = {2026},
  doi          = {10.1145/3786627},
  note         = {\href{https://arxiv.org/abs/2511.20172}{Open-access preprint}},
}

@article{tract,
  author       = {Yoon, Dongha and Min, Younghoon and Kim, Hoshik and Noh, Sam H. and Kim, Jongryool},
  title        = {{TraCT}: Disaggregated {LLM} Serving with {CXL} Shared Memory {KV} Cache at Rack-Scale},
  journal      = {arXiv preprint arXiv:2512.18194},
  year         = {2025},
}

@inproceedings{oasis,
  author       = {Zhong, Yuhong and Berger, Daniel S. and Zardoshti, Pantea and Saurez, Enrique and Nelson, Jacob and Ports, Dan R. K. and Psistakis, Antonis and Fried, Joshua and Cidon, Asaf},
  title        = {{Oasis}: Pooling {PCIe} Devices Over {CXL} to Boost Utilization},
  booktitle    = {Proceedings of the ACM SIGOPS 31st Symposium on Operating Systems Principles (SOSP)},
  pages        = {101--119},
  year         = {2025},
  doi          = {10.1145/3731569.3764812},
}

@inproceedings{cmpi,
  author       = {Wang, Xi and Ma, Bin and Kim, Jongryool and Koh, Byungil and Kim, Hoshik and Li, Dong},
  title        = {{cMPI}: Using {CXL} Memory Sharing for {MPI} One-Sided and Two-Sided Inter-Node Communications},
  booktitle    = {Proceedings of the International Conference for High Performance Computing, Networking, Storage and Analysis (SC)},
  pages        = {2216--2232},
  year         = {2025},
  doi          = {10.1145/3712285.3759816},
}

@inproceedings{octopus,
  author       = {Zhong, Yuhong and Kazhamiaka, Fiodar and Zardoshti, Pantea and Teng, Shuwei and Fonseca, Rodrigo and Hill, Mark D. and Berger, Daniel S.},
  title        = {{Octopus}: Enhancing {CXL} Memory Pods via Sparse Topology},
  booktitle    = {Proceedings of the 23rd USENIX Symposium on Networked Systems Design and Implementation (NSDI)},
  pages        = {1303--1322},
  year         = {2026},
  url          = {https://www.usenix.org/conference/nsdi26/presentation/zhong},
}

@inproceedings{duhu,
  author       = {Men, Qiutong and Wang, Tao and Kim, Jongryool and Yie, Hane (Stella) and Amaro, Emmanuel and Aguilera, Marcos K. and Panda, Aurojit},
  title        = {{Duhu}: Shared Disaggregated Memory for Distributed Data Processing Frameworks},
  booktitle    = {Proceedings of the 20th USENIX Symposium on Operating Systems Design and Implementation (OSDI)},
  pages        = {921--938},
  year         = {2026},
  url          = {https://www.usenix.org/conference/osdi26/presentation/men},
}

@inproceedings{borges,
  author       = {Chen, Haowei and Xiang, Yiming and Jia, Zhipeng and Sun, Yan and Kim, Nam Sung and Witchel, Emmett},
  title        = {{Borges}: A Low-Latency Distributed Shared Log on a {CXL} Memory/{SSD} Hybrid},
  booktitle    = {Proceedings of the ACM SIGOPS 32nd Symposium on Operating Systems Principles (SOSP)},
  pages        = {211--228},
  year         = {2026},
  doi          = {10.1145/3830418.3843906},
}

@inproceedings{tigon,
  author       = {Huang, Yibo and Chen, Haowei and Ni, Newton and Sun, Yan and Chidambaram, Vijay and Tang, Dixin and Witchel, Emmett},
  title        = {{Tigon}: A Distributed Database for a {CXL} Pod},
  booktitle    = {Proceedings of the 19th USENIX Symposium on Operating Systems Design and Implementation (OSDI)},
  pages        = {109--128},
  year         = {2025},
  url          = {https://www.usenix.org/conference/osdi25/presentation/huang-yibo},
}

@inproceedings{hydrarpc,
  author       = {Ma, Teng and Liu, Zheng and Wei, Chengkun and Huang, Jialiang and Zhuo, Youwei and Li, Haoyu and Zhang, Ning and Guan, Yijin and Niu, Dimin and Zhang, Mingxing and Ma, Tao},
  title        = {{HydraRPC}: {RPC} in the {CXL} Era},
  booktitle    = {Proceedings of the 2024 USENIX Annual Technical Conference (USENIX ATC)},
  pages        = {387--395},
  year         = {2024},
  url          = {https://www.usenix.org/conference/atc24/presentation/ma},
}

@inproceedings{lia,
  author       = {Kim, Hyungyo and Wang, Nachuan and Xia, Qirong and Huang, Jinghan and Yazdanbakhsh, Amir and Kim, Nam Sung},
  title        = {{LIA}: A Single-{GPU} {LLM} Inference Acceleration with Cooperative {AMX}-Enabled {CPU}-{GPU} Computation and {CXL} Offloading},
  booktitle    = {Proceedings of the 52nd Annual International Symposium on Computer Architecture (ISCA)},
  pages        = {544--558},
  year         = {2025},
  doi          = {10.1145/3695053.3731092},
}

@inproceedings{teco,
  author       = {Xu, Dong and Feng, Yuan and Shin, Kwangsik and Kim, Daewoo and Jeon, Hyeran and Li, Dong},
  title        = {Efficient Tensor Offloading for Large Deep-Learning Model Training based on {Compute Express Link}},
  booktitle    = {Proceedings of the International Conference for High Performance Computing, Networking, Storage and Analysis (SC)},
  pages        = {1--18},
  year         = {2024},
  doi          = {10.1109/sc41406.2024.00100},
}

@inproceedings{polarcxlmem,
  author       = {Yang, Xinjun and Zhang, Yingqiang and Chen, Hao and Li, Feifei and Fan, Gerry and Kong, Yang and Wang, Bo and Fang, Jing and Wang, Yuhui and Huang, Tao and Hu, Wenpu and Kao, Jim and Jiang, Jianping},
  title        = {Unlocking the Potential of {CXL} for Disaggregated Memory in Cloud-Native Databases},
  booktitle    = {Companion of the 2025 International Conference on Management of Data (SIGMOD)},
  pages        = {689--702},
  year         = {2025},
  doi          = {10.1145/3722212.3724460},
}

@misc{fsdp2docs,
  author       = {{PyTorch Contributors}},
  title        = {{PyTorch} Documentation: \texttt{torch.distributed.fsdp.fully\_shard} ({CPUOffloadPolicy})},
  howpublished = {\url{https://docs.pytorch.org/docs/2.15/distributed.fsdp.fully_shard.html}},
  note         = {Accessed 2026-11},
}

@inproceedings{rdmaguidelines,
  author       = {Kalia, Anuj and Kaminsky, Michael and Andersen, David G.},
  title        = {Design Guidelines for High Performance {RDMA} Systems},
  booktitle    = {Proceedings of the 2016 USENIX Annual Technical Conference (USENIX ATC)},
  pages        = {437--450},
  year         = {2016},
  url          = {https://www.usenix.org/conference/atc16/technical-sessions/presentation/kalia},
}

@misc{xconnuiot,
  author       = {{XConn Technologies}},
  title        = {Overcoming the {AI} Memory Wall: How {CXL} Memory Pooling Powers the Next Leap in Scalable {AI} Computing},
  howpublished = {CXL Consortium blog, \url{https://computeexpresslink.org/blog/overcoming-the-ai-memory-wall-how-cxl-memory-pooling-powers-the-next-leap-in-scalable-ai-computing-4267/}},
  month        = nov,
  year         = {2025},
  note         = {Accessed 2026-11},
}

@misc{xconnhybrid,
  author       = {{XConn Technologies}},
  title        = {{XConn Technologies} Launches the Industry's First and Only Hybrid {CXL 2.0} and {PCIe Gen 5} Switch},
  howpublished = {Press release, PR Newswire, \url{https://www.prnewswire.com/news-releases/xconn-technologies-launches-the-industrys-first-and-only-hybrid-cxl-2-0-and-pcie-gen-5-switch-301895313.html}},
  month        = aug,
  year         = {2023},
  note         = {Accessed 2026-11},
}

@inproceedings{checknrun,
  author       = {Eisenman, Assaf and Matam, Kiran Kumar and Ingram, Steven and Mudigere, Dheevatsa and Krishnamoorthi, Raghuraman and Nair, Krishnakumar and Smelyanskiy, Misha and Annavaram, Murali},
  title        = {{Check-N-Run}: a Checkpointing System for Training Deep Learning Recommendation Models},
  booktitle    = {Proceedings of the 19th USENIX Symposium on Networked Systems Design and Implementation (NSDI)},
  year         = {2022},
}

@inproceedings{ekko,
  author       = {Sima, Chijun and Fu, Yao and Sit, Man-Kit and Guo, Liyi and Gong, Xuri and Lin, Feng and Wu, Junyu and Li, Yongsheng and Rong, Haidong and Aublin, Pierre-Louis and Mai, Luo},
  title        = {{Ekko}: A Large-Scale Deep Learning Recommender System with Low-Latency Model Update},
  booktitle    = {Proceedings of the 16th USENIX Symposium on Operating Systems Design and Implementation (OSDI)},
  year         = {2022},
}

@inproceedings{quickupdate,
  author       = {Matam, Kiran Kumar and Ramezani, Hani and Wang, Fan and Chen, Zeliang and Dong, Yue and Ding, Maomao and Zhao, Zhiwei and Zhang, Zhengyu and Wen, Ellie and Eisenman, Assaf},
  title        = {{QuickUpdate}: a Real-Time Personalization System for Large-Scale Recommendation Models},
  booktitle    = {Proceedings of the 21st USENIX Symposium on Networked Systems Design and Implementation (NSDI)},
  year         = {2024},
}

@inproceedings{math500,
  author       = {Lightman, Hunter and Kosaraju, Vineet and Burda, Yura and Edwards, Harri and Baker, Bowen and Lee, Teddy and Leike, Jan and Schulman, John and Sutskever, Ilya and Cobbe, Karl},
  title        = {Let's Verify Step by Step},
  booktitle    = {Proceedings of the 12th International Conference on Learning Representations (ICLR)},
  year         = {2024},
}

@article{qwen25,
  author       = {Yang, An and Yang, Baosong and Zhang, Beichen and Hui, Binyuan and Zheng, Bo and others},
  title        = {{Qwen2.5} Technical Report},
  journal      = {arXiv preprint arXiv:2412.15115},
  year         = {2024},
}

@article{qwen3,
  author       = {Yang, An and Li, Anfeng and Yang, Baosong and Zhang, Beichen and Hui, Binyuan and others},
  title        = {{Qwen3} Technical Report},
  journal      = {arXiv preprint arXiv:2505.09388},
  year         = {2025},
}

@inproceedings{ddio,
  author       = {Farshin, Alireza and Roozbeh, Amir and Maguire, Jr., Gerald Q. and Kosti{\'c}, Dejan},
  title        = {Reexamining Direct Cache Access to Optimize {I/O} Intensive Applications for Multi-hundred-gigabit Networks},
  booktitle    = {Proceedings of the 2020 USENIX Annual Technical Conference (USENIX ATC)},
  pages        = {673--689},
  year         = {2020},
}

@inproceedings{irn,
  author       = {Mittal, Radhika and Shpiner, Alexander and Panda, Aurojit and Zahavi, Eitan and Krishnamurthy, Arvind and Ratnasamy, Sylvia and Shenker, Scott},
  title        = {Revisiting Network Support for {RDMA}},
  booktitle    = {Proceedings of the 2018 Conference of the ACM Special Interest Group on Data Communication (SIGCOMM)},
  pages        = {313--326},
  year         = {2018},
  doi          = {10.1145/3230543.3230557},
}

@inproceedings{eqds,
  author       = {Olteanu, Vladimir and Eran, Haggai and Dumitrescu, Dragos and Popa, Adrian and Baciu, Cristi and Silberstein, Mark and Nikolaidis, Georgios and Handley, Mark and Raiciu, Costin},
  title        = {An Edge-Queued Datagram Service for All Datacenter Traffic},
  booktitle    = {Proceedings of the 19th USENIX Symposium on Networked Systems Design and Implementation (NSDI)},
  pages        = {761--777},
  year         = {2022},
}

@inproceedings{oscar,
  author       = {Zhang, Zhaochen and Xue, Feiyang and Ning, Rui and He, Keqiang and Antichi, Gianni and Gao, Jiaqi and Yin, Zhimeng and Liu, Kexin and Li, Rui and Cui, Zhengqi and Lin, Zhehao and Cao, Peirui and Chen, Guihai and Tian, Chen},
  title        = {{OSCAR}: {O(1)}-Step Convergence and Readily-Deployable Congestion Control},
  booktitle    = {Proceedings of the 23rd USENIX Symposium on Networked Systems Design and Implementation (NSDI)},
  pages        = {543--570},
  year         = {2026},
}
\end{document}